\documentclass[draftclsnofoot, onecolumn, comsoc, 12pt]{IEEEtran}

\usepackage{color,array,amsthm}
\usepackage{cite}
\usepackage{graphicx}
\usepackage{amsmath,amssymb}
\usepackage{mathrsfs}
\usepackage{bm}
\usepackage{algorithm}
\usepackage{algpseudocode}
\usepackage{pifont}
\usepackage{siunitx}
\usepackage{booktabs,multirow,colortbl}
\usepackage[table]{xcolor}

\definecolor{hl}{HTML}{EAF3FB}
\graphicspath{{images/}}
\theoremstyle{plain}
\newtheorem{proposition}{Proposition}
\newtheoremstyle{remarkstyle}{}{}{\itshape}{}{\bfseries}{:}{ }{\thmname{#1}\thmnumber{ #2}\thmnote{ (#3)}}
\theoremstyle{remarkstyle}
\newtheorem{remark}{Remark}
\DeclareMathOperator{\tr}{tr}
\DeclareMathOperator{\var}{var}
\DeclareMathOperator{\cov}{cov}
\DeclareMathOperator{\spn}{span}
\begin{document}

\title{A\hspace{-0.09em} Chirp\hspace{-0.09em} Never\hspace{-0.09em} Sent:\hspace{-0.09em} Virtual\hspace{-0.09em} FMCW\hspace{-0.09em} Sensing\hspace{-0.09em} via Rainbow\hspace{-0.025em} Beamforming\hspace{-0.025em} for\hspace{-0.025em} LEO\hspace{-0.025em} Satellite\hspace{-0.025em} ISAC}

\author{Haejung~Kim,~\IEEEmembership{Graduate~Student~Member,~IEEE}, and Wonjae~Shin,~\IEEEmembership{Senior~Member,~IEEE}%
\thanks{Haejung Kim and Wonjae Shin are with the School of Electrical Engineering, Korea University, Seoul 02841, South Korea (e-mail: haejung@korea.ac.kr; wjshin@korea.ac.kr).  W. Shin is also with the Laboratory for Information
and Decision Systems (LIDS), Massachusetts Institute of Technology (MIT),
Cambridge, MA 02139, USA. \textit{(Corresponding author: Wonjae Shin)}}%
\thanks{A part of this work has been submitted to the IEEE International Conference on Communications (ICC), 2027~\cite{kim2027icc}.}%
}

\maketitle

\begin{abstract}
Low Earth orbit (LEO) communications satellites provide wide-area coverage. In bistatic LEO integrated sensing and communications (ISAC), a ground radar receiver exploits the echoes of the satellite's communication signals from aerial targets without dedicated sensing transmissions, but cannot control the communication waveform. In this paper, we put forth Rainbow-FMCW, which enables virtual frequency-modulated continuous-wave (FMCW) sensing at the receiver while simultaneously observing a wide angular sector. The key idea is to turn two wideband beamforming limitations into a sensing mechanism. First, rainbow beamforming exploits the beam-squint effect through true-time-delay elements and phase shifters for simultaneous angular coverage. Second, Rainbow-FMCW uses time-varying rainbow beamforming to sweep the narrow subband observed in each direction along a triangular trajectory, forming a \emph{virtual chirp}. The virtual chirp induces a delay-dependent temporal phase progression, enabling FMCW range estimation with an unmodified waveform. Our closed-form Fisher information expressions show that the triangular sweep adds range information while preserving angle and velocity information at fixed received energy. 
In the multi-target extension, Rainbow-FMCW retains range information from slot-to-slot phase changes even when overlapping echoes degrade the ranging performance of static rainbow beamforming.
We jointly optimize the number of slots and the sweep bandwidth to minimize the position error bound (PEB) and develop a two-step estimator that separates delay from Doppler. Compared with static rainbow beamforming, Rainbow-FMCW reduces the PEB by 42\% or achieves the same PEB with about half the bandwidth, and its position root-mean-square error approaches the PEB and is up to 85\% lower at the same transmit power. To achieve the same PEB, Rainbow-FMCW requires up to 96\% less observation time than beam sweeping.
\end{abstract}


\section{Introduction}
With thousands of communication satellites already in orbit~\cite{kodheli2021satellite}, integrated sensing and communications (ISAC) that reuses their signals to sense aerial targets has attracted growing interest~\cite{li2022beamsquint,park2025bistatic,blazquez2024passive}. Most ISAC studies design the transmitted signal within the tradeoff between communication and sensing, for example superimposing a radar signal on the communication signal or slightly modifying the communication waveform so that sensing can exploit it~\cite{sturm2011waveform,liu2022integrated,xiong2023fundamental}. These approaches, however, split the transmit resources between communication and sensing, and the two signals interfere with each other, which costs communication performance and degrades the sensing accuracy~\cite{liu2022integrated,xiong2023fundamental}. A ground-based radar receiver therefore has to exploit the echoes of the communication signals with the carrier, bandwidth and precoder chosen for the communication system~\cite{griffiths2005passive,berger2010passive}. At the same time, the receiver is required to detect targets in unknown directions and estimate their ranges using the available signal bandwidth. Wideband receive beamforming, however, faces two limitations in meeting these requirements, namely i) the wideband beam-squint effect and ii) the per-direction narrow subband.

\textit{i) Wideband beam-squint effect}: A wideband receive array with phase shifters (PSs) suffers from the beam-squint effect~\cite{wang2019beamsquint,wan2021hybrid,li2022beamsquint,dai2022delayphase}, in which the beam direction varies with frequency. The array gain toward the intended target is thus not uniform over the band, which reduces the received echo energy and effective bandwidth, degrading both detection and range accuracy. True-time-delay (TTD) elements compensate for the beam-squint effect and steer the receive beam toward one direction at all frequencies. To find a target in an unknown direction, however, the steered beam has to scan the angular sector over time. The time required to scan increases with the sector width. Rainbow beamforming instead deliberately exploits the beam-squint effect. By combining TTDs and PSs, rainbow beamforming steers each frequency in a different direction and observes the entire sector simultaneously~\cite{boljanovic2021fast,tan2021wideband}, and has recently been applied to ISAC~\cite{park2026commag,luo2024yolo,gao2023isac}.

\textit{ii) Per-direction narrow subband}: In ISAC, the simultaneous angular coverage of rainbow beamforming comes at the cost of reduced bandwidth in each direction. Since the receive beam maps different frequencies to different directions, the echo of a target is observed over only a narrow subband at a time, limiting the range accuracy.  
Multiple YOLO~\cite{luo2024yolo} attempts to observe the target at different frequencies by repeating the observation with different frequency-to-angle mappings. Each repetition, however, requires reconfiguring all TTDs, which can be impractical~\cite{yan2022energy}, and the mappings are not optimized for range estimation. Therefore, the challenge is to extract additional range information from the narrow-subband observations while keeping the TTD settings fixed.

Frequency-modulated continuous-wave (FMCW) radar is a well-established  sensing technique   widely used in applications such as automotive radar~\cite{stove1992linear,patole2017automotive}. Unmodulated continuous-wave (CW) radar can estimate only the velocity, whereas FMCW radar transmits and receives a chirp, a single tone whose frequency changes over time, and estimates the range from the temporal phase. Specifically, mixing the echo with a reference copy of the transmitted chirp turns the delay into a beat frequency. Since bandwidth is an expensive resource, communication systems can carry data on multiple subcarriers simultaneously through frequency-division multiplexing, most prominently  orthogonal frequency-division multiplexing (OFDM)~\cite{weinstein1971data}. 
In contrast, a single sensing chirp  uses only one  frequency at a time, leaving the rest of the band unused at that instant. 
The challenge, then, is to achieve FMCW-like ranging at the receiver while the transmitter continues to send data across all subcarriers simultaneously.

\begin{table}[!t]
  \centering
  \caption{Sensing capabilities and communication waveform reuse in Rainbow-FMCW and related schemes.
}
  \label{tab:compare}
  \footnotesize
  \setlength{\tabcolsep}{0pt}
  \renewcommand{\arraystretch}{1.22}

  \definecolor{rfHead}{HTML}{214F76}
  \definecolor{rfTint}{HTML}{E5EFF6}
  \definecolor{rfMuted}{HTML}{747C82}
  \newcommand{\rfYes}{\ding{51}}
  \newcommand{\rfNo}{\textcolor{rfMuted}{\ding{55}}}
  \newcommand{\rfGroup}[1]{\textbf{#1}}
  \begin{tabular}{@{}>{\raggedright\leftskip=3pt\arraybackslash}p{.238\textwidth}
      >{\centering\arraybackslash}p{.083\textwidth}
      >{\centering\arraybackslash}p{.104\textwidth}
      >{\centering\arraybackslash}p{.083\textwidth}
      >{\centering\arraybackslash}p{.104\textwidth}
      >{\centering\arraybackslash}p{.104\textwidth}@{}}
    \toprule
    \multirow[c]{3}{*}[-2pt]{\hspace*{3pt}\textbf{Scheme}}
    & \multicolumn{1}{c}{\rfGroup{Velocity}}
    & \multicolumn{2}{c}{\rfGroup{Range}}
    & \multicolumn{2}{c}{\rfGroup{System properties}} \\
    \cmidrule(lr){2-2}\cmidrule(lr){3-4}\cmidrule(lr){5-6}
    & Across & Across & Across & Full sector & Waveform \\[-1.5pt]
    & slots & frequencies & slots & at once & reuse \\
    \midrule
    CW radar~\cite{skolnik2001introduction} & \rfYes & \rfNo  & \rfNo  & \rfNo  & \rfNo  \\
    FMCW radar~\cite{stove1992linear} & \rfYes & \rfNo  & \rfYes & \rfNo  & \rfNo  \\
    TTD beam sweep~\cite{hashemi2008integrated} & \rfYes & \rfYes & \rfNo  & \rfNo  & \rfYes \\
    Static rainbow~\cite{boljanovic2021fast,luo2024yolo} & \rfYes & \rfYes & \rfNo  & \rfYes & \rfYes \\
    \rowcolor{rfTint}
    \textbf{Rainbow-FMCW}
                                 & \rfYes & \rfYes & \rfYes & \rfYes & \rfYes \\
    \bottomrule
  \end{tabular}
\end{table}

In this paper, we put forth Rainbow-FMCW, which forms a virtual FMCW chirp at the receiver without requiring the satellite to transmit one. Rainbow-FMCW shifts the subband steered toward the target over time by updating only the PSs while keeping the TTDs fixed, so that the observed frequency follows a triangular  trajectory over a coherent processing interval (CPI). Rainbow-FMCW thereby turns beam squint and the narrow subband into a sensing mechanism. First, beam squint is exploited for angular coverage, so that Rainbow-FMCW observes the entire sector simultaneously. Second, the narrow subband, which can be approximated as a single tone in each direction, is swept over time to form a virtual chirp. As in FMCW radar, the delay appears as a beat frequency over time, and the up- and down-sweeps enable separation of the delay-dependent beat frequency and the Doppler shift. Table~\ref{tab:compare} compares Rainbow-FMCW with the related schemes. Among these schemes, only Rainbow-FMCW obtains range information from measurements  across both frequencies and slots while observing the entire sector simultaneously and leaving the satellite communication waveform unchanged.

\begin{figure}[!t]
\centering
\includegraphics[width=\textwidth]{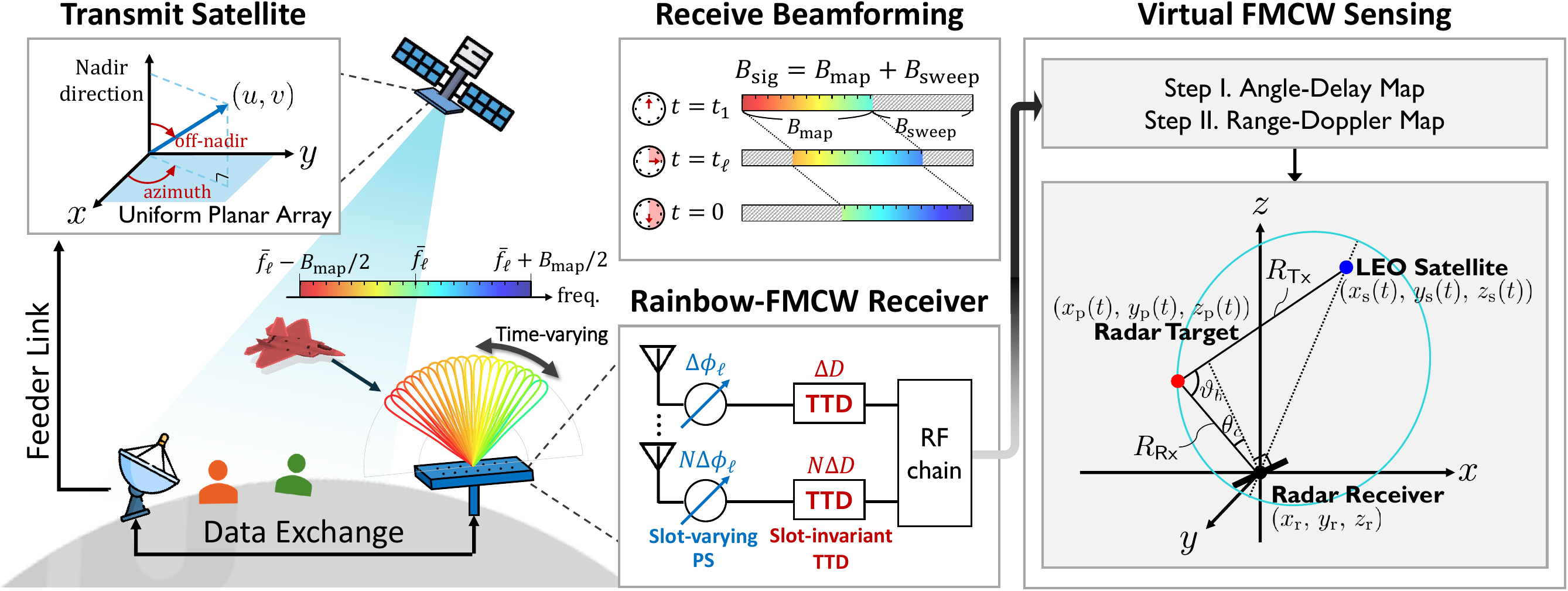}
\caption{System architecture of Rainbow-FMCW for bistatic LEO satellite ISAC. The ground receiver combines the antenna outputs into a single RF chain through slot-invariant TTDs and slot-varying PSs. The PS update moves the mapped band $B_{\rm map}$ inside the signal band $B_{\rm sig}$ over a span $B_{\rm sweep}$, and the receiver estimates the angle, the delay and the Doppler shift of the target in two steps.}\label{fig:sys}
\end{figure}

\subsection{Contributions}
\begin{itemize}
\item We propose Rainbow-FMCW, a receive beamforming scheme that enables virtual FMCW sensing with an unmodified communication signal, as shown in Fig.~\ref{fig:sys}. Rainbow-FMCW forms a virtual chirp without additional bandwidth, observation time or hardware. Through the virtual chirp, Rainbow-FMCW obtains range information from two sources, the narrow subband within each slot and the frequency sweep across the slots, while observing the entire sector simultaneously.
\item To quantify the sensing gains of Rainbow-FMCW and reveal design rules for the sweep, we derive closed-form expressions for the Fisher information, in which the range information consists of a within-slot term and an across-slot term. We then prove that the triangular sweep adds range information relative to static rainbow beamforming while preserving angle and velocity information for a given received energy. We further show that the across-slot range information is robust to the interference between multiple targets.
\item We jointly optimize the number of slots and the sweep bandwidth to minimize the position error bound (PEB) under Doppler and CPI constraints. Based on the closed-form analysis, we further derive a rule that sets the sweep bandwidth without prior knowledge of the target position, which extends Rainbow-FMCW to the initial acquisition.
\item Building on the virtual chirp, we develop a two-step estimator that processes the echoes as if the satellite had transmitted a chirp. Analogous to triangular FMCW radar, the estimator separates the delay from the Doppler shift through the up- and down-sweeps of the virtual chirp. Rainbow-FMCW thus reduces the position root-mean-square error (RMSE) of the static rainbow by 48--85\%.
\end{itemize}

\subsection{Notations}
Herein, standard letters, lower-case boldface letters, and upper-case boldface letters indicate scalars, vectors, and matrices, respectively. The imaginary unit is defined as $j\triangleq\sqrt{-1}$. Notations $(\cdot)^{\mathsf T}$, $(\cdot)^{\mathsf H}$, $(\cdot)^*$, and $\|\cdot\|$ identify the transpose, conjugate transpose, complex conjugate, and $\ell_2$-norm, respectively. $\tr(\cdot)$ denotes the trace operator, and $\spn\{\cdot\}$ denotes the linear span. $\Re\{\cdot\}$ denotes the real part of a complex number. $\mathcal{CN}(0,\sigma^2)$ represents a complex Gaussian random variable with zero mean and variance $\sigma^2$.

\section{System Model}
We consider a cooperative bistatic low Earth orbit (LEO) ISAC system, as shown in Fig.~\ref{fig:sys}. A LEO satellite serves $K$ ground users on a multicarrier downlink~\cite{3gpp38211,humphreys2023signal} whose subcarriers span the entire signal bandwidth $B_{\rm sig}$ centered at the carrier frequency $f_c$. A ground-based radar receiver observes the echo from an aerial target. The gateway provides the radar receiver with the transmitted signals and the corresponding timing information. 

\subsection{Geometry and Target Motion}
A CPI consists of $L$ slots of length $T_{\rm slot}$. Time $t$ is measured from the CPI center, and slot $\ell\in\{1,\dots,L\}$ is centered at $t_\ell=(\ell-\frac{L+1}{2})T_{\rm slot}$. Let $\mathbf s(t)=(x_{\rm s}(t),y_{\rm s}(t),z_{\rm s}(t))$, $\mathbf r=(x_{\rm r},y_{\rm r},z_{\rm r})$ and $\mathbf p(t)=(x_{\rm p}(t),y_{\rm p}(t),z_{\rm p}(t))$ denote the positions of the satellite, receiver and target. The bistatic delay is then $\tau(t)=(\|\mathbf p(t)-\mathbf s(t)\|+\|\mathbf p(t)-\mathbf r\|)/c$, where $c$ is the speed of light.

The receiver predicts a nominal delay $\hat\tau(t)$ from the satellite ephemeris and the target Doppler on a coarse range--Doppler map~\cite{berger2010passive,stein1981algorithms,howland2005fm}. During tracking, the receiver predicts $\hat\tau(t)$ from the estimates of the previous CPI. The receiver compensates for $\hat\tau(t)$ and the corresponding Doppler shift. The residual delay is $\tau_{\rm res}(t)=\tau(t)-\hat\tau(t)$, and the residual Doppler shift is $\nu_{\rm res}(t)=-f_c\,d\tau_{\rm res}(t)/dt$. Over a CPI, the residual Doppler shift is modeled as $\nu_{\rm res}(t)=\nu_c+\dot\nu_ct$. Integrating $\nu_{\rm res}(t)$ gives
\begin{equation}
 \tau_{\rm res}(t)=\tau_c-\frac{1}{f_c}\Big(\nu_ct+\frac12\dot\nu_ct^{2}\Big),
 \label{eq:tau}
\end{equation}
where $\tau_c=\tau_{\rm res}(0)$. The target angle $\theta(t)$ from the broadside of the receive array is modeled over a CPI as
\begin{equation}
 \theta(t)=\theta_c+\dot\theta_ct .
 \label{eq:theta}
\end{equation}
Since $T_{\rm slot}$ is sufficiently short, the delay and the angle within slot $\ell$ are approximated by their values at the slot center $t_\ell$. The parameters of interest are the angle $\theta_c$, the residual delay $\tau_c$ and the residual Doppler shift $\nu_c$. The angle rate $\dot\theta_c$, the Doppler rate $\dot\nu_c$, the echo amplitude and the echo phase are nuisance parameters.

\subsection{Satellite Transmitter}
As shown in Fig.~\ref{fig:sys}, the satellite is equipped with a uniform planar array (UPA) of $N_{\rm Tx}$ elements with the array response vector $\mathbf a(f,u,v)\in\mathbb C^{N_{\rm Tx}\times1}$ at frequency $f$ toward the direction $(u,v)$ of the UV-plane \cite{park2026rainbow}. The satellite serves the $K$ users by transmitting
the precoded baseband signal\begin{equation}
 \mathbf x(t)=\sum_{k=1}^{K}\mathbf w_ks_k(t),
 \label{eq:x}
\end{equation}
where $\mathbf w_k$ is the precoder of user $k$ with $\sum_k\|\mathbf w_k\|^2=P_t$ and $s_k(t)$ is the corresponding unit-power data signal. The radio frequency is expressed as $f=f_c+f_{\rm bb}$, where $f_{\rm bb}\in[-B_{\rm sig}/2,B_{\rm sig}/2]$ is the baseband frequency. The spectrum of the signal radiated toward the target at $(u_{\rm T},v_{\rm T})$ is
\begin{equation}
 \bar X(f_{\rm bb})=\mathbf a^{\mathsf H}(f_c+f_{\rm bb},u_{\rm T},v_{\rm T})\,\mathbf X(f_{\rm bb}),
 \label{eq:S}
\end{equation}
where $\mathbf X(f_{\rm bb})$ denotes the Fourier transform of $\mathbf x(t)$.

\subsection{Time-Varying Rainbow Receiver with Fixed TTDs}
The radar receiver is a uniform linear array (ULA) of $N$ elements with element gain $G_{\rm e}$ and half-wavelength spacing $d$. The $n$-th element applies a TTD of $n\Delta D$ and a phase shift of $n\Delta\phi_\ell$, and the element outputs are combined into a single radio-frequency (RF) chain, as shown in Fig.~\ref{fig:sys}. The $n$-th element lies at $(n-\frac{N+1}{2})d$ from the array center $\mathbf r$, and the far-field array response in slot $\ell$ at frequency $f$ is
\begin{align}
 G_\ell(f,\theta)&=\sum_{n=1}^{N}e^{\,jn(\Delta\phi_\ell-2\pi f\Delta D)}\,e^{\,j2\pi f(n-\frac{N+1}{2})\frac dc\sin\theta}\nonumber\\
 &=e^{\,j\frac{N+1}{2}(\Delta\phi_\ell-2\pi f\Delta D)}\,\frac{\sin(N\Delta\chi_\ell/2)}{\sin(\Delta\chi_\ell/2)},
 \label{eq:G}
\end{align}
where $\Delta\chi_\ell=\Delta\phi_\ell-2\pi f\Delta D+2\pi f\frac dc\sin\theta$. The response peaks at $\Delta\chi_\ell\equiv0\pmod{2\pi}$, i.e., frequency $f$ is steered to
\begin{equation}
 \theta_\ell(f)=\arcsin\Big[\frac cd\Big(\Delta D-\frac{\Delta\phi_\ell}{2\pi f}\Big)\Big].
 \label{eq:map}
\end{equation}

In slot $\ell$, the receiver maps the band of width $B_{\rm map}$ centered at $\bar f_\ell$ onto the sector of half-width $\alpha$ centered at $\theta_0$. Setting $\theta_\ell(\bar f_\ell\pm B_{\rm map}/2)=\theta_0\pm\alpha$ in \eqref{eq:map} gives the values of the TTD and the PS. Since $|\bar f_\ell-f_c|\ll f_c$, the TTD does not depend on the slot index $\ell$ and becomes
\begin{equation}
 \Delta D=\frac{\cos\theta_0\sin\alpha}{B_{\rm map}}+\frac dc\sin\theta_0\cos\alpha,
 \label{eq:D}
\end{equation}
while the PS becomes
\begin{equation}
 \Delta\phi_\ell=2\pi\bar f_\ell\Big(\Delta D-\frac dc\sin\theta_0\cos\alpha\Big).
 \label{eq:phi}
\end{equation}
Only the PS setting varies with the slot index $\ell$. Varying $\Delta\phi_\ell$ across slots shifts the mapped band along the frequency axis, while the TTD setting stays fixed. The sequence $\{\bar f_\ell\}$ defines the frequency schedule to be designed. The static rainbow~\cite{luo2024yolo}, illustrated in Fig.~\ref{fig:sched}(a), corresponds to $\bar f_\ell=f_c$ for all slots $\ell$.

\section{Observation Model and Fisher Information}\label{sec:obs}
\subsection{Received Echo Signal}
The target is modeled as a point scatterer. Based on the bistatic radar equation, the echo amplitude $\beta$ is given by
\begin{equation}
\beta^2=\frac{G_{\rm s}G_{\rm e}\,\lambda^2\,\sigma_{\rm RCS}\cos(\vartheta_{\rm b}/2)}{(4\pi)^3R_{\rm Tx}^2R_{\rm Rx}^2},
 \label{eq:beta}
\end{equation}
where $G_{\rm s}$ is the element gain of the satellite array, $\lambda=c/f_c$, and $\sigma_{\rm RCS}\cos(\vartheta_{\rm b}/2)$ is the bistatic radar cross section (RCS) at bistatic angle $\vartheta_{\rm b}$ \cite{park2025bistatic}. $R_{\rm Tx}$ and $R_{\rm Rx}$ are the satellite--target and target--receiver distances, as shown in Fig.~\ref{fig:sys}. The direct path from the satellite is reconstructed from the shared signal and the ephemeris, and is removed through successive interference cancellation~\cite{colone2009multistage}. After the nominal compensation, the RF-chain output in slot $\ell$ is
\begin{equation}
 y_\ell(t)=\beta e^{j\varphi_\beta}\sum_{n=1}^{N}e^{\,jn\Delta\phi_\ell}\,\bar x\big(t-\tau_{\rm res}(t_\ell)-D_n(t_\ell)\big)\,e^{-j2\pi f_c(\tau_{\rm res}(t_\ell)+D_n(t_\ell))}+z_\ell(t),
 \label{eq:yt}
\end{equation}
for $|t-t_\ell|\le T_{\rm slot}/2$, where $D_n(t_\ell)=n\Delta D-(n-\frac{N+1}{2})\frac dc\sin\theta(t_\ell)$ is the delay of the $n$-th element relative to the array center, $\bar x$ is the baseband signal radiated toward the target, whose spectrum is given in \eqref{eq:S}, $z_\ell(t)$ is white Gaussian noise and $\varphi_\beta$ is the unknown phase of the echo. After the discrete Fourier transform (DFT) of each slot, whose length is much larger than the delay spread across the array, the receiver processes the DFT bins within the mapped band. The DFT of slot $\ell$ at frequency $f$ is
\begin{equation}
 \mu_\ell(f)=\beta e^{j\varphi_\beta}\,\bar X_\ell(f-f_c)\,G_\ell\big(f,\theta(t_\ell)\big)\,e^{-j2\pi f\tau_{\rm res}(t_\ell)} .
 \label{eq:mu}
\end{equation}
In \eqref{eq:mu}, $\bar X_\ell$ is the DFT of $\bar x$ in slot $\ell$, the array response $G_\ell$ forms the passband toward the target and moves with the schedule, and the exponential is the delay phase. The observations are modeled as $y_\ell(f)=\mu_\ell(f)+z_\ell(f)$, where the noise terms $z_\ell(f)$ are independent and identically distributed (i.i.d.) as $\mathcal{CN}(0,\sigma^2)$ with $\sigma^2=NN_0$. Here, $N_0$ denotes the noise power spectral density per element. The unknowns are $\bm\zeta=[\beta,\varphi_\beta,\dot\theta_c,\dot\nu_c,\theta_c,\tau_c,\nu_c]^{\mathsf T}$.

\subsection{Exact Fisher Information}
Let $\mu_{\ell,m}=\mu_\ell(f_m)$, where $f_m$ denotes the $m$-th frequency sample in the mapped band. We define the signature vector $\mathbf h_i\in\mathbb C^{LM}$ of the parameter $\zeta_i$, which stacks the normalized derivatives $h_{i,\ell,m}\triangleq(\partial\mu_{\ell,m}/\partial\zeta_i)/\mu_{\ell,m}$ of the $M$ frequency samples of each slot over the $L$ slots. The resulting entries are
\begin{equation}
\begin{aligned}
 &h_{\beta,\ell,m}=\frac{1}{\beta},\quad h_{\varphi,\ell,m}=j,\quad h_{\tau,\ell,m}=-j2\pi f_m,\quad h_{\nu,\ell,m}=j2\pi\frac{f_m}{f_c}t_\ell,\quad h_{\dot\nu,\ell,m}=j\pi\frac{f_m}{f_c}t_\ell^{2},\\
 &h_{\theta,\ell,m}=\frac{\partial G_\ell/\partial\theta}{G_\ell},\quad h_{\dot\theta,\ell,m}=t_\ell h_{\theta,\ell,m}.
\end{aligned}
 \label{eq:sig}
\end{equation}
For observations in i.i.d. complex Gaussian noise, the Fisher information matrix (FIM) is given by~\cite{kay1993fundamentals}
\begin{equation}
 [\mathbf J]_{ik}=\frac{2}{\sigma^2}\Re\bigg\{\sum_{\ell,m}\frac{\partial\mu_{\ell,m}^*}{\partial\zeta_i}\frac{\partial\mu_{\ell,m}}{\partial\zeta_k}\bigg\}=\kappa\langle\mathbf h_i,\mathbf h_k\rangle_w,
 \label{eq:fim}
\end{equation}
where $\kappa\triangleq2\beta^2/\sigma^2$, $w_{\ell,m}\triangleq|\bar X_\ell(f_m-f_c)|^2|G_\ell(f_m,\theta(t_\ell))|^2$ is the energy weight of frequency sample $m$ in slot $\ell$, and $\langle\mathbf g,\mathbf h\rangle_w\triangleq\Re\{\sum_{\ell,m}g_{\ell,m}^*h_{\ell,m}w_{\ell,m}\}$. The Cram\'er--Rao bound (CRB) of $\zeta_i$ is $[\mathbf J^{-1}]_{ii}$~\cite{kay1993fundamentals}. Eliminating the nuisance parameters via the Schur complement yields the equivalent FIM (EFIM) $\mathbf J_{\rm eff}$ of $(\theta_c,\tau_c)$ \cite{shen2010fundamental}. Let $\mathbf P=[\partial\mathbf p(0)/\partial\theta_c,\ \partial\mathbf p(0)/\partial\tau_c]$ denote the Jacobian of the target position at $t=0$, expressed in the two resolved coordinates, with respect to $(\theta_c,\tau_c)$. The PEB is then
\begin{equation}
 \mathrm{PEB}=\sqrt{\tr\big(\mathbf P\mathbf J_{\rm eff}^{-1}\mathbf P^{\mathsf T}\big)} .
 \label{eq:peb}
\end{equation}
The exact PEB~\eqref{eq:peb} is used for both design and evaluation. However, this matrix expression provides limited insight into how the frequency schedule affects the estimation accuracy. Section~\ref{sec:cf} therefore derives closed-form expressions for the Fisher information of each parameter of interest.

\section{Closed-Form Fisher Information Analysis and Frequency Sweep Design}\label{sec:cf}
For a scalar parameter $\zeta_i$, the EFIM is given by the minimum weighted least-squares residual \cite{scharf1993geometry}:
\begin{equation}
 J_{i}\triangleq\frac{1}{[\mathbf J^{-1}]_{ii}}=\kappa\min_{\mathbf c}\Big\|\mathbf h_i-\sum_{k\neq i}c_k\mathbf h_k\Big\|_w^2 ,
 \label{eq:proj}
\end{equation}
where $\|\mathbf h\|_w^2=\langle\mathbf h,\mathbf h\rangle_w$.

To obtain closed-form expressions, we approximate $f_m/f_c\approx1$ in $\mathbf h_\nu$ and $\mathbf h_{\dot\nu}$, and assume that the passband shape and the received energy are identical across slots. We define the energy received in slot $\ell$, the total received energy, the weighted mean frequency in slot $\ell$ and the time moments as $W_\ell=\sum_mw_{\ell,m}$, $W=\sum_\ell W_\ell$, $\tilde f_\ell=\sum_mf_mw_{\ell,m}/W_\ell$ and $m_k=\sum_\ell W_\ell t_\ell^k/W$, respectively. The weighted mean frequency $\tilde f_\ell$ represents the frequency at which the target is observed in slot $\ell$. Since the slot times are symmetric about $t=0$, the odd moments vanish, i.e., $m_1=m_3=0$. We use $\var_\ell(\cdot)$ to denote the variance within slot $\ell$ with weights $w_{\ell,m}/W_\ell$, and $\var(\cdot)$ and $\cov(\cdot,\cdot)$ to denote the variance and the covariance over slots with weights $W_\ell/W$. For compact notation, let $\mathbf t=[t_1,\dots,t_L]^{\mathsf T}$, $\mathbf t^2=[t_1^2,\dots,t_L^2]^{\mathsf T}$ and $\tilde{\mathbf f}=[\tilde f_1,\dots,\tilde f_L]^{\mathsf T}$.

\subsection{Range, Angle, Velocity and Position Information}
\textit{1) Range:} The delay signature $\mathbf h_\tau$, with entries $-j2\pi f_m$, is purely imaginary. Thus, only $\mathbf h_\varphi$, $\mathbf h_\nu$ and $\mathbf h_{\dot\nu}$ can be nonorthogonal to $\mathbf h_\tau$. These signatures span $\mathcal S=j\spn\{\mathbf 1,\mathbf t,\mathbf t^2\}$. Decomposing the residual in \eqref{eq:proj} into within-slot and across-slot components gives
\begin{equation}
\begin{aligned}
 J_{\tau}&=\kappa\min_{\mathbf q\in\mathcal S}\|\mathbf h_\tau-\mathbf q\|_w^2\\
 &=\kappa4\pi^2\bigg[\underbrace{\sum_\ell W_\ell\,\var_\ell(f)}_{\text{within-slot}}+\underbrace{\min_{c_0,c_1,c_2}\sum_\ell W_\ell\big(\tilde f_\ell-c_0-c_1t_\ell-c_2t_\ell^2\big)^2}_{\text{across-slot}}\bigg].
\end{aligned}
 \label{eq:Jtau}
\end{equation}
The across-slot term is the minimum weighted error in fitting $\tilde{\mathbf f}$ to $\spn\{\mathbf 1,\mathbf t,\mathbf t^2\}$. The first (within-slot) term in \eqref{eq:Jtau} arises from the narrow subband of each slot and is also present in the static rainbow. The second (across-slot) term captures the additional information provided by the time-varying schedule.

\textit{2) Angle:} From \eqref{eq:G}, the angle signature $\mathbf h_\theta$ is real. Thus, only $\mathbf h_\beta$ and $\mathbf h_{\dot\theta}$ can be nonorthogonal to $\mathbf h_\theta$, and \eqref{eq:proj} gives
\begin{equation}
 J_\theta=\kappa\min_{c_1,c_2}\|\mathbf h_\theta-c_1\mathbf h_\beta-c_2\mathbf h_{\dot\theta}\|_w^2=\kappa W\,\var_\ell(h_\theta).
 \label{eq:Jtheta}
\end{equation}
Since $\var_\ell(h_\theta)$ depends only on the shape of the array response around $\tilde f_\ell$, which is identical across slots, the frequency schedule affects $J_\theta$ only through $W$.

\textit{3) Velocity:} The Doppler signature $\mathbf h_\nu$, with entries $j2\pi t_\ell$, is purely imaginary. Thus, only $\mathbf h_\varphi$, $\mathbf h_{\dot\nu}$ and $\mathbf h_\tau$ can be nonorthogonal to $\mathbf h_\nu$, and \eqref{eq:proj} gives
\begin{equation}
 J_{\nu}=\kappa\min_{c_1,c_2,c_3}\|\mathbf h_\nu-c_1\mathbf h_\varphi-c_2\mathbf h_{\dot\nu}-c_3\mathbf h_\tau\|_w^2.
 \label{eq:Jnu0}
\end{equation}
For an even frequency schedule, $\mathbf h_\varphi$, $\mathbf h_{\dot\nu}$ and $\mathbf h_\tau$ are even in $t_\ell$, and hence orthogonal to the odd signature $\mathbf h_\nu$, i.e., the delay and the Doppler shift are decoupled. Thus, \eqref{eq:Jnu0} reduces to
\begin{equation}
 J_\nu=\kappa\|\mathbf h_\nu\|_w^2=\kappa4\pi^2Wm_2 .
 \label{eq:Jnu}
\end{equation}

\textit{4) Position:} The angle and delay signature residuals are real and imaginary, respectively. Thus, $\mathbf J_{\rm eff}$ is diagonal, and \eqref{eq:peb} reduces to
\begin{equation}
 \mathrm{PEB}^2=\frac{\|\partial\mathbf p/\partial\theta_c\|^2}{J_\theta}+\frac{\|\partial\mathbf p/\partial\tau_c\|^2}{J_\tau}.
 \label{eq:pebcf}
\end{equation}

\subsection{Design Rules from the Closed-Form Analysis}
The closed-form expressions yield two design rules for the frequency schedule, stated in the following propositions.

\begin{proposition}[\textbf{Range Information Gain}]\label{prop:1}
A schedule provides additional range information only if $\tilde{\mathbf f}\notin\spn\{\mathbf 1,\mathbf t,\mathbf t^2\}$, with the gain proportional to the across-slot term in \eqref{eq:Jtau}.
\end{proposition}

\begin{proposition}[\textbf{Decoupling Under Even Schedules}]\label{prop:2}
If $\{\tilde f_\ell\}$ is even in $t_\ell$, delay and Doppler are decoupled, and angle and velocity information are independent of the schedule for a fixed received energy $W$.
\end{proposition}

\begin{figure}[!t]
\centering
\includegraphics[width=0.66\textwidth]{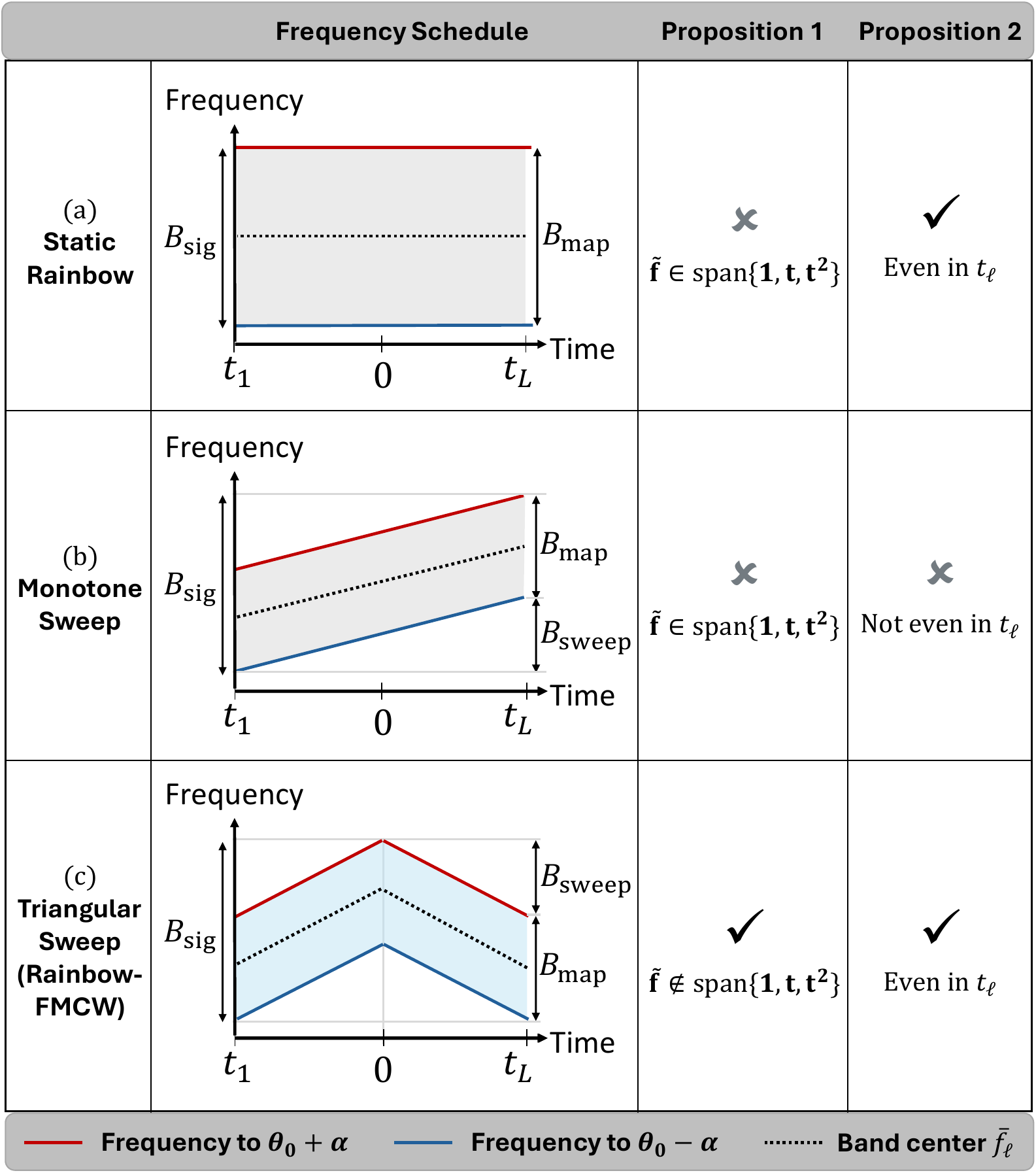}
\caption{Frequency schedules over a CPI. The shaded region is the mapped band of width $B_{\rm map}$.}\label{fig:sched}
\end{figure}

Proposition~\ref{prop:1} identifies the schedule condition that adds across-slot range information to the within-slot range information, namely $\tilde{\mathbf f}\notin\spn\{\mathbf 1,\mathbf t,\mathbf t^2\}$. Proposition~\ref{prop:2} identifies the schedule condition that preserves the velocity information, namely an even schedule. Fig.~\ref{fig:sched} compares three representative schedules under these two conditions. The static rainbow in Fig.~\ref{fig:sched}(a) keeps $\tilde f_\ell$ constant, which is even in $t_\ell$ but lies in $\spn\{\mathbf 1,\mathbf t,\mathbf t^2\}$. A monotone schedule in Fig.~\ref{fig:sched}(b), in which $\tilde f_\ell$ increases linearly over the CPI, lies in $\spn\{\mathbf 1,\mathbf t,\mathbf t^2\}$ but is not even in $t_\ell$. The across-slot range information then vanishes: delay and  Doppler shift both contribute to the same linear phase term and cannot be separated from the slot phases alone. The symmetric triangular sweep in Fig.~\ref{fig:sched}(c), in contrast, is even in $t_\ell$ and lies outside $\spn\{\mathbf 1,\mathbf t,\mathbf t^2\}$, so the triangular sweep attains the range information gain of Proposition~\ref{prop:1} while preserving the angle and velocity information for a fixed received energy. We refer to this virtual-FMCW scheme as \emph{Rainbow-FMCW}, with the frequency schedule
\begin{equation}
 \bar f_\ell=f_c+\frac{B_{\rm sweep}}{2}-B_{\rm sweep}\frac{|2\ell-L-1|}{L-1},\qquad L\ \text{odd},
 \label{eq:tri}
\end{equation}
where $B_{\rm sweep}=B_{\rm sig}-B_{\rm map}$ denotes the available sweep bandwidth, i.e., the range over which the center frequency can vary while the mapped band stays within the signal band.
Among  schedules satisfying the conditions of Propositions~\ref{prop:1} and~\ref{prop:2}, the triangular sweep in \eqref{eq:tri} has two further advantages. First, the observed frequency changes at a constant rate within each half of the CPI. The delay-induced phase increment between adjacent slots is therefore constant within each half, producing a constant beat frequency with opposite delay-dependent contributions on the two halves, as detailed in  Section~\ref{sec:vchirp}. Second, the triangular sweep spans $B_{\rm sweep}$ once per half-CPI, using every slot interval. At fixed bandwidth and slot grid, this gives the smallest frequency step among time-symmetric, constant-rate sweeps  and thus the widest unambiguous delay interval for across-slot sensing.

\subsection{Virtual Chirp of Rainbow-FMCW}\label{sec:vchirp}

When the target moves, the phase of the target echo contains both a delay-dependent and a Doppler-dependent temporal phase progression, and range estimation requires separating the delay from the Doppler shift. Conventional FMCW radar achieves this separation by transmitting an up-chirp and a down-chirp~\cite{stove1992linear}. Rainbow-FMCW instead realizes the virtual chirp at the receiver by varying the frequency $\tilde f_\ell$ at which the target is observed. From \eqref{eq:map}--\eqref{eq:phi}, the target at $\theta$ is observed at
\begin{equation}
 \tilde f_\ell=\bar f_\ell+\delta(\theta),\quad
 \delta(\theta)=\frac{B_{\rm map}(\sin\theta-\sin\theta_0\cos\alpha)}{2\cos\theta_0\sin\alpha}.
 \label{eq:fobs}
\end{equation}
Since $\delta(\theta)$ is fixed by the target angle, the receiver controls the observed frequency $\tilde f_\ell$ through the design of the schedule $\{\bar f_\ell\}$. Each direction observes only a narrow subband, which is approximately a single tone, so the sweep of $\tilde f_\ell$ forms a chirp at the receiver, as in FMCW radar. For clarity, the derivation sets $\dot\theta_c=\dot\nu_c=0$, whereas the Fisher information in Section~\ref{sec:obs} and the estimator in Section~\ref{sec:est} account for the angle rate $\dot\theta_c$ and the Doppler rate $\dot\nu_c$.

Inserting the residual delay \eqref{eq:tau} into \eqref{eq:mu} gives the phase of the received signal in slot $\ell$ at the observed frequency $\tilde f_\ell$ as
\begin{equation}
 \psi_\ell=-2\pi\tilde f_\ell\tau_c+2\pi\nu_ct_\ell,
 \label{eq:psigen}
\end{equation}
with $\tilde f_\ell/f_c\approx1$ in the Doppler term. Inserting the schedule \eqref{eq:tri} into \eqref{eq:fobs} gives $\tilde f_\ell=\tilde f_{\rm peak}-k|t_\ell|$, and \eqref{eq:psigen} becomes
\begin{equation}
 \psi_\ell=
 \begin{cases}
 -2\pi\tilde f_{\rm peak}\tau_c+2\pi(\nu_c-k\tau_c)\,t_\ell, & t_\ell<0,\\
 -2\pi\tilde f_{\rm peak}\tau_c+2\pi(\nu_c+k\tau_c)\,t_\ell, & t_\ell\ge0,
 \end{cases}
 \label{eq:psitri}
\end{equation}
where $\tilde f_{\rm peak}=f_c+B_{\rm sweep}/2+\delta(\theta)$ and $k=2B_{\rm sweep}/((L-1)T_{\rm slot})$ is the sweep rate. The Doppler shift contributes a linear term $\nu_ct_\ell$ over the entire CPI, whereas the delay contributes a V-shaped term $k\tau_c|t_\ell|$.

\begin{figure}[!t]
\centering
\includegraphics[width=0.543\textwidth]{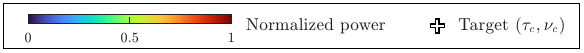}\\[2pt]
\includegraphics[width=0.32\textwidth]{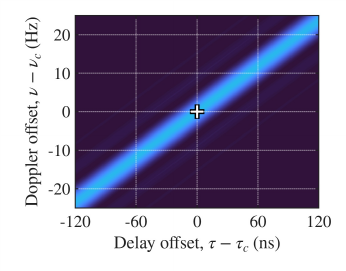}\hfill
\includegraphics[width=0.32\textwidth]{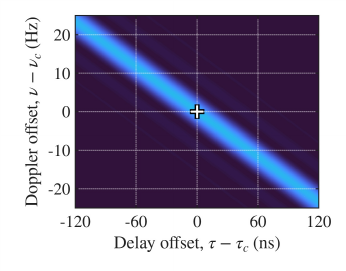}\hfill
\includegraphics[width=0.32\textwidth]{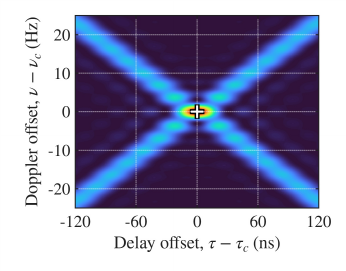}\\[-8pt]
\makebox[0.32\textwidth]{\hspace*{0.0434\textwidth}\small (a) Virtual up-chirp ($t_\ell<0$)}\hfill\makebox[0.32\textwidth]{\hspace*{0.0434\textwidth}\small (b) Virtual down-chirp ($t_\ell\ge0$)}\hfill\makebox[0.32\textwidth]{\hspace*{0.0434\textwidth}\small (c) Coherent sum of (a) and (b)}\par
\caption{Virtual chirp of Rainbow-FMCW. Noise-free power of the coherent sum of the slot echoes after the phase progression of the delay and Doppler shift at each point is compensated, versus the offsets from the target, normalized to the maximum of (c). The cross marks the target $(\tau_c,\nu_c)$. Each half of the CPI gives a ridge along a line, and the two lines have opposite slopes and cross only at the target.}\label{fig:updown}
\end{figure}

Within each half of the CPI, the temporal phase progression \eqref{eq:psitri} is thus linear in $t_\ell$, at the rate $2\pi f_{\rm up}$ with $f_{\rm up}=\nu_c-k\tau_c$ on the virtual up-chirp and $2\pi f_{\rm down}$ with $f_{\rm down}=\nu_c+k\tau_c$ on the virtual down-chirp. Here, $k\tau_c$ is the beat frequency of the virtual chirp, and the two rates yield
\begin{equation}
 \tau_c=\frac{f_{\rm down}-f_{\rm up}}{2k},\qquad \nu_c=\frac{f_{\rm up}+f_{\rm down}}{2}.
 \label{eq:sep}
\end{equation}
Fig.~\ref{fig:updown} visualizes the separation \eqref{eq:sep}. At each point $(\tau,\nu)$ of the map, the slot phases that \eqref{eq:psitri} predicts for $(\tau,\nu)$ are compensated, and the slot echoes are summed. The compensated echoes of the up-chirp and down-chirp slots each align in phase along a whole line in the $(\tau,\nu)$ plane, as in Fig.~\ref{fig:updown}(a) and (b). Each half alone thus cannot separate the delay from the Doppler shift. The two lines cross only at $(\tau_c,\nu_c)$ of \eqref{eq:sep}, so the power of the sum over both halves peaks only at the target, as in Fig.~\ref{fig:updown}(c). The triangular sweep of the observed frequency thus enables the receiver to estimate the delay from the temporal phase progression across the slots.

The virtual FMCW sensing principle also applies to multiple targets. Overlapping echoes can couple the Fisher information across targets. This coupling can substantially degrade the PEB of each target under static rainbow beamforming, which relies solely on the within-slot range information. By contrast, Rainbow-FMCW induces a common frequency shift in every direction according to \eqref{eq:fobs}. Targets at different angles therefore follow virtual chirps with different center frequencies in each slot. For sufficiently separated targets, the resulting across-slot range information is weakly coupled across targets.

\begin{proposition}[\textbf{Multi-Target Separability}]\label{prop:3}
{In the presence of multiple targets, Rainbow-FMCW retains at least a fraction $(1-\gamma^2)$ of the single-target across-slot range information:
\begin{equation}
 J_\tau^{\rm ac,multi}\ge(1-\gamma^2)\,J_\tau^{\rm ac}.
\end{equation}
Here, $\gamma$ is the across-slot correlation between the echoes of the target of interest and its neighbor whose arrival angles are $\theta_1$ and $\theta_2$, respectively. For large $N$, at least 98.35\% of the single-target across-slot range information is retained when the angular separation, measured in the sine domain, is  the null-to-null beamwidth or more, i.e., 
\mbox{$|\sin\theta_1-\sin\theta_2|\ge4/N$}.}
\end{proposition}

\begin{proof}
See Appendix~\ref{app:a}.
\end{proof}

\begin{remark}[Multi-Target Coupling in Static Rainbow Beamforming]\label{rem:static}
Static rainbow beamforming relies solely on the within-slot range information. Appendix~\ref{app:a} shows that this information vanishes whenever the angular separation $|\sin\theta_1-\sin\theta_2|$ is a multiple of $2/N$, making the PEB  unbounded even at some large angular separations. As shown in Fig.~\ref{fig:res2}(b) in Section~\ref{sec:num}, the PEB of static rainbow beamforming increases sharply near such angular separations. In contrast, the PEB of Rainbow-FMCW remains close to its single-target value beyond the null-to-null beamwidth, consistent with the range-information bound in Proposition~\ref{prop:3}.
\end{remark}
\subsection{Joint Design of Slot Count and Sweep Bandwidth}\label{sec:opt}

A larger $B_{\rm sweep}$ yields
more across-slot range information but narrows the mapped band,
reducing the received energy $W$. To balance these effects, we formulate the PEB minimization problem as
\begin{subequations}\label{eq:opt}
\begin{align}
\mathscr{P}_1:\ \underset{L,\,B_{\rm sweep}}{\text{minimize}}\quad & \mathrm{PEB}(L,B_{\rm sweep}) \nonumber\\
\text{subject to}\quad & c_\nu(L,B_{\rm sweep})\le(1+\varepsilon)\,c_\nu(L,0), \label{eq:opt_dop}\\
& L\in\{3,5,7,\dots\}, \label{eq:opt_odd}\\
& (L-1)\,T_{\rm slot}\le T_{\max}, \label{eq:opt_cpi}\\
& 0\le B_{\rm sweep}<B_{\rm sig}, \label{eq:opt_bw}
\end{align}
\end{subequations}
where the objective is the PEB \eqref{eq:peb} at the prior target position and $c_\nu=([\mathbf J^{-1}]_{\nu\nu})^{1/2}$ is the Doppler root CRB. \eqref{eq:opt_dop} allows the Doppler bound to exceed the static rainbow bound with the same $L$ by at most a fraction $\varepsilon$. The design parameter $\varepsilon$ thus sets how much velocity information is traded for range. \eqref{eq:opt_odd} keeps the triangular schedule even. \eqref{eq:opt_cpi} limits the CPI to $T_{\max}$ to meet the update interval of the tracker. \eqref{eq:opt_bw} ensures that the swept band stays inside the transmit signal band.

The problem $\mathscr{P}_1$ is a mixed-integer problem whose objective is not convex in $B_{\rm sweep}$. In \eqref{eq:Jtau} and \eqref{eq:Jtheta}, the range and angle information grows with $L$, since a larger $L$ collects more energy over a longer observation. In \eqref{eq:Jnu}, the Doppler information enters \eqref{eq:opt_dop} only as a ratio for the same $L$, so \eqref{eq:opt_dop} does not depend on $L$. The optimal number of slots is therefore $L^\star=L_{\max}$, the largest odd $L$ that satisfies \eqref{eq:opt_cpi}. With $L$ fixed, $B_{\rm sweep}^\star$ is generally obtained by a grid search over the sweep bandwidths that satisfy \eqref{eq:opt_dop} and \eqref{eq:opt_bw}, using the PEB computed from the exact EFIM.

Using the closed-form expressions for the Fisher information derived in Section~\ref{sec:cf}, $B_{\rm sweep}^\star$ can be obtained in a simpler way. Proposition~\ref{prop:2} implies that the Doppler information of the triangular sweep depends on $B_{\rm sweep}$ only through $W$, which is proportional to $B_{\rm map}=B_{\rm sig}-B_{\rm sweep}$. The Doppler root CRB thus grows by the factor $(B_{\rm sig}/B_{\rm map})^{1/2}$ relative to the static rainbow, and \eqref{eq:opt_dop} becomes
\begin{equation}
 B_{\rm sweep}\le B_{\max}\triangleq B_{\rm sig}\big[1-(1+\varepsilon)^{-2}\big].
 \label{eq:Bc1}
\end{equation}

Furthermore, the closed-form expression shows that the PEB, as a function of $B_{\rm sweep}$, has at most one local maximum followed by at most one local minimum. The proof is given in Appendix~\ref{app:b}. $B_{\rm sweep}^\star$ is therefore one of two or three candidates: $0$, $B_{\max}$, and the local minimum if it lies in $(0,B_{\max})$. The receiver compares the PEB at these candidates and adopts the smallest. Section~\ref{sec:num} compares the resulting PEB with that of the grid search.

\begin{remark}[Sweep Bandwidth Selection Without Prior Knowledge of Target Position]\label{rem:acq}
At initial acquisition, the target position required by problem $\mathscr{P}_1$ is unknown. The receiver instead uses the approximate rule derived in Appendix~\ref{app:c}:
\begin{equation}
 B_{\rm sweep}=
 \begin{cases}
 B_{\max}, & \max_{\mathbf{p}\in\mathcal{R}}\frac{A_\theta(\mathbf{p})}{A_\tau(\mathbf{p})}<\omega(\varepsilon),\\[6pt]
 0, & \text{\normalfont otherwise}.
 \end{cases}
 \label{eq:acq}
\end{equation}
Here, $\mathcal{R}$ denotes the surveillance region,  $A_\theta(\mathbf{p})/A_\tau(\mathbf{p})$ is the ratio of the angle term to the delay term of \eqref{eq:pebcf} for the static rainbow beamforming, and $\omega(\varepsilon)$ is the threshold in \eqref{eq:gammaeps}. Intuitively, the farthest candidate position is the least favorable for sweeping under the large $N$, so the receiver uses the full sweep only if it improves the PEB even there. 
\end{remark}

\section{Virtual FMCW Estimator}\label{sec:est}

\begin{figure}[!t]
\centering
\includegraphics[width=\textwidth]{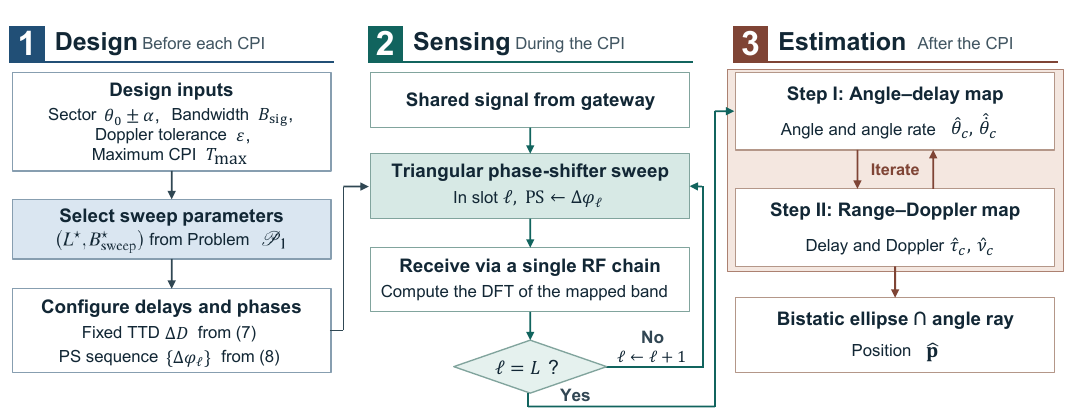}
\caption{Operation flow of Rainbow-FMCW. The sweep is designed before the CPI, the PS settings are updated during the CPI to implement the triangular frequency sweep, and the two-step estimator processes the DFT bins within the mapped band.}\label{fig:flow}
\end{figure}

This section develops an estimator that exploits the virtual chirp formed at the receiver. As shown in Fig.~\ref{fig:flow}, the estimator operates after the CPI with the optimal $L^\star$ and $B_{\rm sweep}^\star$.

Separating the delay phase of \eqref{eq:mu} into a spectral phase slope within each slot and a temporal phase progression across the slots gives the received signal at frequency sample $m$ of slot $\ell$ as
\begin{equation}
\begin{aligned}
 y_\ell(f_m)={}&\beta e^{j\varphi_\beta}\,\bar X_\ell(f_m-f_c)\,G_\ell\big(f_m,\theta(t_\ell)\big)\\
 &\times\underbrace{e^{-j2\pi(f_m-\tilde f_\ell)\tau_{\rm res}(t_\ell)}}_{\text{spectral phase slope}}\,\underbrace{e^{-j2\pi\tilde f_\ell\tau_{\rm res}(t_\ell)}}_{\text{temporal phase progression}}\\
 &+z_\ell(f_m).
\end{aligned}
 \label{eq:struct}
\end{equation}
In \eqref{eq:struct}, the angle enters only through the array response $G_\ell$, which sets the magnitude of the received signal in each slot. In contrast, the delay and the Doppler shift enter through both phase terms. The angle can therefore be estimated from the magnitude of the received signal before the phases are resolved. We thus develop a two-step estimator: Step I estimates the angle, and Step II estimates the delay and the Doppler shift.

Let $\mathbf y_\ell=[y_\ell(f_1),\dots,y_\ell(f_M)]^{\mathsf T}$ collect the $M$ frequency samples of slot $\ell$, and let $\mathbf y=[\mathbf y_1^{\mathsf T},\dots,\mathbf y_L^{\mathsf T}]^{\mathsf T}\in\mathbb C^{LM}$ stack the samples of all slots. Both steps maximize the log-likelihood of $\mathbf y$ over a grid of candidates and refine the grid maximum with quadratic interpolation~\cite{stein1981algorithms}, giving an angle--delay map in Step I and a range--Doppler map in Step II.

\begin{figure}[!t]
\centering
\includegraphics[width=0.977\textwidth]{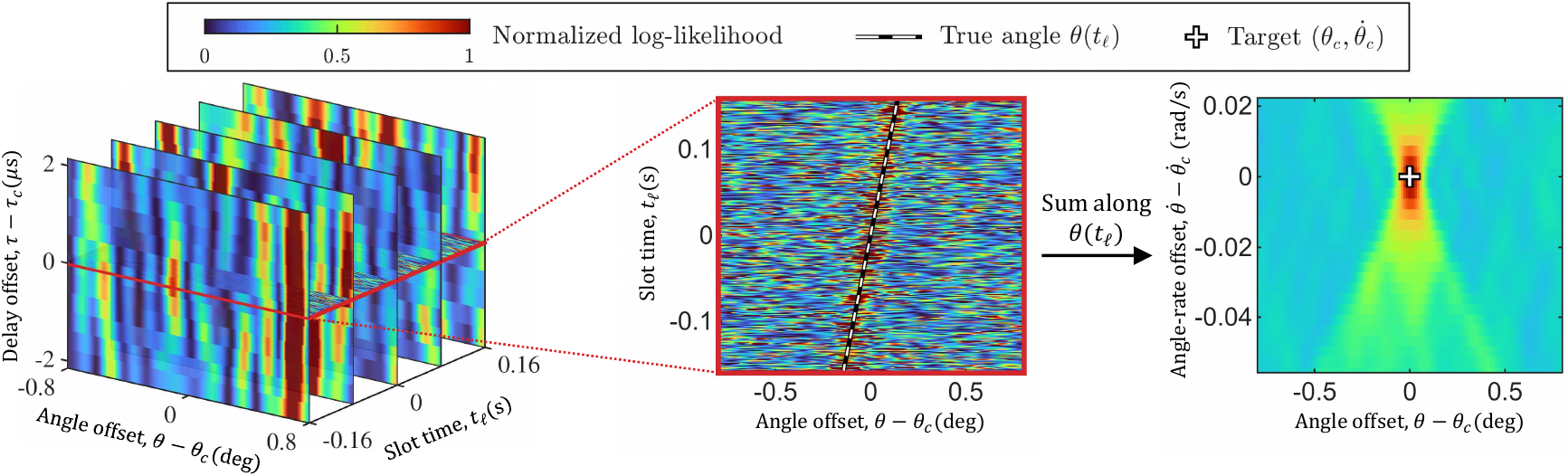}\\[1pt]
\makebox[\textwidth][l]{\makebox[0pt][l]{\hspace*{0.179\textwidth}\makebox[0pt]{\small (a) Slot maps and the cut at $\hat\tau_{\rm I}$}}\makebox[0pt][l]{\hspace*{0.553\textwidth}\makebox[0pt]{\small (b) Cut at $\tau=\hat\tau_{\rm I}$}}\makebox[0pt][l]{\hspace*{0.893\textwidth}\makebox[0pt]{\small (c) Sum over all slots}}}\par
\caption{Step I, angle--delay map. Rainbow-FMCW at $P_t=30$~dBW with one noise realization, versus the offsets from the target. The maps show the terms of the log-likelihood \eqref{eq:llI} normalized to the peak of (c). (a) $|\Gamma_\ell(\theta,\tau)|^2$ of several slots over the coarse delay grid, with the cut at $\tau=\hat\tau_{\rm I}$ outlined in red. (b) $|\Gamma_\ell(\theta,\hat\tau_{\rm I})|^2$ of all slots on the cut. (c) $Q(\theta,\dot\theta,\hat\tau_{\rm I})$ of \eqref{eq:Q}, the sum of (b) along the line $\theta+\dot\theta t_\ell$, versus the angle and the angle rate.}\label{fig:stage1}
\end{figure}

\medskip\noindent\textbf{Step I) Angle--Delay Map}

Step I estimates the angle $\theta_c$ and the angle rate $\dot\theta_c$ from the magnitude of the received signal in each slot. The temporal phase progression in \eqref{eq:struct} is constant over the samples of a slot and is thus absorbed, together with $\beta e^{j\varphi_\beta}$, into an unknown gain $\beta_\ell e^{j\varphi_\ell}$. With the i.i.d. Gaussian noise, the log-likelihood of \eqref{eq:struct} for the unknown parameters is
\begin{equation}
\begin{aligned}
 &\ln p(\mathbf y\,|\,\theta,\dot\theta,\tau,\{\beta_\ell,\varphi_\ell\})\\
 &=-\frac1{\sigma^2}\sum_{\ell,m}\Big|y_\ell(f_m)-\beta_\ell e^{j\varphi_\ell}\bar X_\ell(f_m-f_c)\,G_\ell(f_m,\theta+\dot\theta t_\ell)\,e^{-j2\pi f_m\tau}\Big|^2+\text{const}.
\end{aligned}
 \label{eq:llIa}
\end{equation}

The log-likelihood is quadratic in $\beta_\ell e^{j\varphi_\ell}$. Completing the square gives the maximizer $\hat\beta_\ell e^{j\hat\varphi_\ell}=\Gamma_\ell(\theta+\dot\theta t_\ell,\tau)/W_\ell$, where
\begin{equation}
 \Gamma_\ell(\theta,\tau)=\sum_my_\ell(f_m)\,\bar X_\ell^*(f_m-f_c)\,G_\ell^*(f_m,\theta)\,e^{\,j2\pi f_m\tau}
 \label{eq:gamma}
\end{equation}
is the matched filter of slot $\ell$~\cite{kay1993fundamentals}. Inserting it into \eqref{eq:llIa} gives
\begin{equation}
 \max_{\theta,\dot\theta,\tau,\{\beta_\ell,\varphi_\ell\}}\ln p(\mathbf y\,|\,\theta,\dot\theta,\tau,\{\beta_\ell,\varphi_\ell\})=\max_{\theta,\dot\theta,\tau}\sum_{\ell=1}^{L}\frac{\big|\Gamma_\ell(\theta+\dot\theta t_\ell,\tau)\big|^2}{\sigma^2W_\ell}+\text{const}.
 \label{eq:llI}
\end{equation}
The delay, however, remains in \eqref{eq:llI} and is searched over a grid. Dropping the common factor $1/(\sigma^2W_\ell)$, Step I estimates the angle and the angle rate as

\begin{equation}
\begin{aligned}
 (\hat\theta_c,\hat{\dot\theta}_c)&=\arg\max_{\theta,\dot\theta}\,\max_{\tau}\,Q(\theta,\dot\theta,\tau),\\
 Q(\theta,\dot\theta,\tau)&=\sum_{\ell=1}^{L}\big|\Gamma_\ell(\theta+\dot\theta t_\ell,\tau)\big|^2.
\end{aligned}
 \label{eq:Q}
\end{equation}

Of the two delay-dependent phase terms in \eqref{eq:struct}, Step I uses only the spectral phase slope, so the delay $\hat\tau_{\rm I}$ that maximizes $Q$ is coarse. The fine delay is therefore obtained in Step II from both the spectral phase slope and the temporal phase progression.
Fig.~\ref{fig:stage1}(a) shows $|\Gamma_\ell(\theta,\tau)|^2$ of Step I for several slots. Each slot map exhibits a narrow angular response but a broad delay response, yielding only a coarse delay estimate. Fig.~\ref{fig:stage1}(b) shows the cut of the slot maps at $\hat\tau_{\rm I}$ for all slots, in which the target follows the dashed line $\theta(t_\ell)$. Fig.~\ref{fig:stage1}(c) shows $Q(\theta,\dot\theta,\hat\tau_{\rm I})$, which sums the slot terms along the angle track $(\theta+\dot\theta t_\ell)$ and peaks at the target.

\begin{figure}[!t]
\centering
\includegraphics[width=0.306\textwidth]{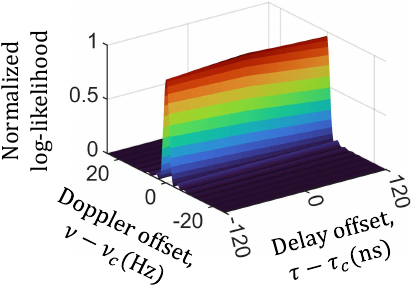}\hfill
\includegraphics[width=0.361\textwidth]{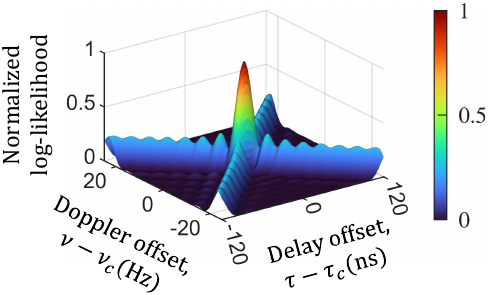}\hfill
\includegraphics[width=0.290\textwidth]{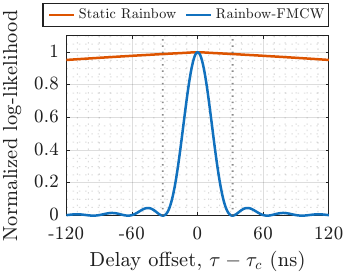}\\[1pt]
\makebox[0.306\textwidth]{\small (a) Static rainbow}\hfill\makebox[0.361\textwidth]{\small (b) Rainbow-FMCW\hspace{0.04\textwidth}}\hfill\makebox[0.290\textwidth]{\small (c) $\Lambda(\tau,\nu_c,\dot\nu_c)$}\par
\caption{Step II range--Doppler map, i.e., the noise-free log-likelihood \eqref{eq:llII} at $\dot\nu=\dot\nu_c$ normalized to its peak: (a) static rainbow and (b) Rainbow-FMCW versus the delay and Doppler offsets from the target, and (c) both schemes versus the delay offset at $\nu=\nu_c$.}\label{fig:rdmap}
\end{figure}

\medskip\noindent\textbf{Step II) Range--Doppler Map}

Step II estimates the delay $\tau_c$, the Doppler shift $\nu_c$ and the Doppler rate $\dot\nu_c$ with the angle $\hat\theta_c$ and the angle rate $\hat{\dot\theta}_c$ estimated in Step I. As shown in \eqref{eq:llIa}--\eqref{eq:llI}, maximizing the log-likelihood over the gain $\beta e^{j\varphi_\beta}$ of \eqref{eq:mu} gives
\begin{equation}
 \max_{\beta,\varphi_\beta}\ln p(\mathbf y\,|\,\tau,\nu,\dot\nu,\beta,\varphi_\beta)=\frac{\Lambda(\tau,\nu,\dot\nu)}{\sigma^2W}+\text{const},
 \label{eq:llII}
\end{equation}
and Step II estimates the delay, the Doppler shift and the Doppler rate as
\begin{equation}
\begin{aligned}
 (\hat\tau_c,\hat\nu_c,\hat{\dot\nu}_c)&=\arg\max_{\tau,\nu,\dot\nu}\,\Lambda(\tau,\nu,\dot\nu),\\
 \Lambda(\tau,\nu,\dot\nu)&=\Big|\sum_{\ell=1}^{L}e^{-j2\pi\frac{\tilde f_\ell}{f_c}(\nu t_\ell+\frac12\dot\nu t_\ell^2)}\,\Gamma_\ell\big(\hat\theta_c+\hat{\dot\theta}_ct_\ell,\tau\big)\Big|^2 .
\end{aligned}
 \label{eq:Lambda}
\end{equation}

Fig.~\ref{fig:rdmap} shows $\Lambda(\tau,\nu,\dot\nu_c)$ without noise, normalized to its peak. For the static rainbow in Fig.~\ref{fig:rdmap}(a), $\tilde f_\ell$ is the same in every slot, so only the spectral phase slope carries the delay, and $\Lambda$ forms a ridge along the delay axis. For Rainbow-FMCW in Fig.~\ref{fig:rdmap}(b), the up- and down-chirp ridges of Section~\ref{sec:vchirp} cross in a single peak at the target. Along the delay axis at $\nu=\nu_c$, $\Lambda$ of Rainbow-FMCW in Fig.~\ref{fig:rdmap}(c) has its first null at $|\tau-\tau_c|=1/B_{\rm sweep}$. As in FMCW radar~\cite{stove1992linear}, the sweep bandwidth sets the delay resolution, whereas $\Lambda$ of the static rainbow changes only on the scale of the inverse subband width.

The estimator operates the two steps iteratively. Given the estimates $(\hat\tau_c,\hat\nu_c,\hat{\dot\nu}_c)$ of Step II, the log-likelihood over the angle track becomes
\begin{equation}
 \max_{\theta,\dot\theta}\ln p(\mathbf y\,|\,\theta,\dot\theta,\hat\tau_c,\hat\nu_c,\hat{\dot\nu}_c)=\max_{\theta,\dot\theta}\frac{\Big|\sum_{\ell=1}^{L}e^{-j2\pi\frac{\tilde f_\ell}{f_c}(\hat\nu_ct_\ell+\frac12\hat{\dot\nu}_ct_\ell^2)}\,\Gamma_\ell\big(\theta+\dot\theta t_\ell,\hat\tau_c\big)\Big|^2}{\sigma^2W}+\text{const}.
 \label{eq:angleII}
\end{equation}
Unlike $Q$ in \eqref{eq:Q}, which adds the slots noncoherently, \eqref{eq:angleII} adds them coherently after aligning their phases and thus yields a more accurate angle. The estimator therefore alternates between \eqref{eq:angleII} and \eqref{eq:Lambda}, maximizing the same log-likelihood over the angle track and over the delay and Doppler parameters in turn, as in Fig.~\ref{fig:flow}. An update is accepted only when $\Lambda$ increases, and the alternation stops when one round increases $\Lambda$ by less than a threshold $\eta$. The bistatic delay $\hat\tau(0)+\hat\tau_c$ places the target on an ellipse with foci at the satellite and the receiver, and the position estimate $\hat{\mathbf p}$ is the intersection of the ellipse with the ray from the receiver in the direction $\hat\theta_c$.

\begin{figure}[!t]
\centering
\includegraphics[width=0.6\textwidth]{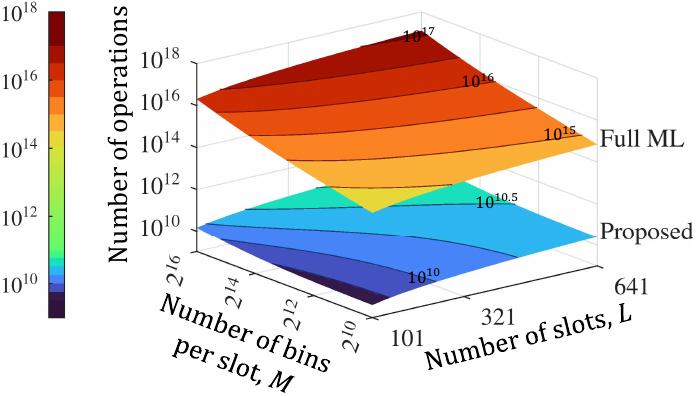}
\caption{Number of operations of one round of the proposed estimator and of the full maximum-likelihood (ML) search, versus the number of slots $L$ and the number of frequency samples per slot $M$.}\label{fig:complexity}
\end{figure}

\medskip\noindent\textbf{Computational Complexity}

A change of the candidate angle shifts the array response along the frequency axis, as \eqref{eq:G} shows. With the width of the array response fixed at its value at $\theta_0$, the matched-filter outputs of all $M$ candidate angles for a fixed $\tau$ follow from one convolution, computed with one pair of fast Fourier transforms per slot. Step I requires $\mathcal O\big(N_{\tau,{\rm I}}LM(\log M+N_{\dot\theta})\big)$ operations, where $N_{\tau,{\rm I}}$ and $N_{\dot\theta}$ are the numbers of coarse delays and angle rates, and Step II requires $\mathcal O(LMN_\tau+LN_\tau N_\nu N_{\dot\nu})$ operations with grid sizes $N_\tau$, $N_\nu$ and $N_{\dot\nu}$. Each additional round adds Step II and an angle search with $\mathcal O\big(LM(\log M+N_{\dot\theta})\big)$ operations. The full maximum-likelihood (ML) search repeats Step II for each of the $MN_{\dot\theta}$ pairs of the angle and the angle rate, which requires $\mathcal O\big(MN_{\dot\theta}(LMN_\tau+LN_\tau N_\nu N_{\dot\nu})\big)$ operations. For the parameters of Table~\ref{tab:sim}, the full ML search requires about $1.5\times10^5$ times the operations of one round of the proposed estimator, as Fig.~\ref{fig:complexity} shows.

\section{Simulation Results}\label{sec:num}

\begin{table}[!t]
\centering
\caption{Simulation parameters for the bistatic LEO ISAC system.}
\label{tab:sim}
\footnotesize
\setlength{\tabcolsep}{4pt}
\renewcommand{\arraystretch}{1.08}
\begin{tabular}{@{}lll@{}}
\hline
\textbf{Category} & \textbf{Parameter} & \textbf{Value} \\
\hline
Channel
& Carrier frequency $f_c$ & 20~GHz \\
& Bandwidth $B_{\rm sig}$ & 100~MHz \\[3pt]
Satellite
& Position & $(-123.7,\,0,\,340)$~km \\
& Number of antennas $N_{\rm Tx}$ & 64 ($8\times8$ UPA) \\
& Element gain $G_{\rm s}$ & 6~dBi \\
& Transmit power $P_t$ & 30~dBW \\
& Served user position ($K=1$)& $(3,\,0,\,0)$~km \\
& Precoder & Maximum ratio transmission \\[3pt]
Radar
& Position & $(0,\,0,\,0)$~km \\
receiver
& Array broadside & $20^\circ$ from zenith \\
& Number of antennas $N$ & \num{1024} (ULA) \\
& Element gain $G_{\rm e}$ & 15~dBi \\
& System temperature & 150~K \\
& Angular sector $\theta_0\pm\alpha$ & $27^\circ\pm40^\circ$ \\[3pt]
Target
& Monostatic RCS $\sigma_{\rm RCS}$ & 100~m$^2$ \\
& Position & $(7.31,\,0,\,6.82)$~km \\
& Velocity & $(230,\,0,\,0)$~m/s \\[3pt]
Design
& Slot length $T_{\rm slot}$ & 1~ms \\
& Maximum CPI $T_{\max}$ & 0.32~s ($L_{\max}=321$) \\
& Doppler tolerance $\varepsilon$ & 0.2 \\[3pt]
Estimator
& Residual-delay window $\tau_{\rm w}$ & $2.14$~$\mu$s \\
& Frequency samples per slot $M$ & \num{6001} \\
& Angle-rate grid & $\pm0.04$~rad/s, step 0.003~rad/s \\
& Step-I delay grid & 11 points, step 390~ns \\
& Step-II delay grid & $\pm\tau_{\rm w}$, step 4~ns \\
& Doppler grid & $\pm10$~Hz, step 0.1~Hz \\
& Doppler-rate grid & $\pm20$~Hz/s, step 0.25~Hz/s \\
& Stopping threshold $\eta$ & $10^{-6}$ \\
\hline
\end{tabular}
\end{table}

Table~\ref{tab:sim} summarizes the simulation parameters for a Ka-band LEO downlink~\cite{3gpp38821,3gpp381015} with a single target, with the positions defined in the coordinate system of Fig.~\ref{fig:sys}. The number of slots and the sweep bandwidth are jointly optimized by solving Problem~$\mathscr{P}_1$.

\begin{figure}[!t]
\centering
\includegraphics[width=0.331\textwidth]{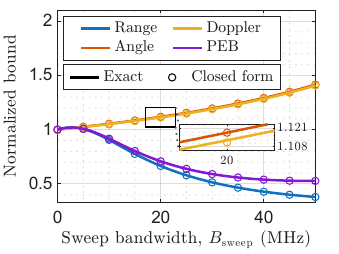}\hfill\includegraphics[width=0.322\textwidth]{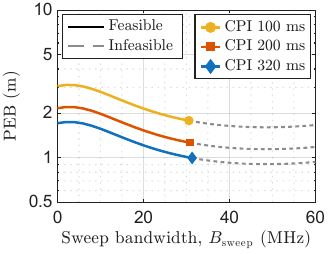}\hfill\includegraphics[width=0.327\textwidth]{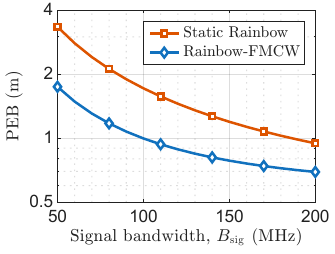}\\[1pt]
\makebox[0.331\textwidth]{\small (a)}\hfill\makebox[0.322\textwidth]{\small (b)}\hfill\makebox[0.327\textwidth]{\small (c)}\par
\caption{Rainbow-FMCW versus the static rainbow. (a) Root CRBs from the closed-form expressions (markers) and the exact EFIM (lines) versus the sweep bandwidth at $L=321$, normalized by the static rainbow bounds. (b) PEB versus the sweep bandwidth for three CPIs. Dashed lines denote the sweep bandwidths infeasible for $\mathscr{P}_1$. (c) PEB versus the signal bandwidth at $L=L_{\max}$. For each $B_{\rm sig}$, $B_{\rm sweep}$ of Rainbow-FMCW is obtained by solving $\mathscr{P}_1$.}\label{fig:res1}
\end{figure}

\subsection{Sweep Bandwidth Tradeoff}
Fig.~\ref{fig:res1}(a) shows the tradeoff between the gain in range information and the loss in received energy. As $B_{\rm sweep}$ grows, the received energy decreases in proportion to $B_{\rm map}=B_{\rm sig}-B_{\rm sweep}$, and the angle and Doppler bounds increase by the factor $\sqrt{B_{\rm sig}/B_{\rm map}}$. The range bound instead decreases steeply, since the across-slot term grows with $B_{\rm sweep}^2$. The PEB combines the angle and range bounds and thus lies between the two curves. The closed-form expressions (circles) and the exact EFIM (lines) differ by at most 0.6\% for all four bounds, which confirms the analysis of Section~\ref{sec:cf}.

\subsection{PEB Reduction and Bandwidth Saving}
Fig.~\ref{fig:res1}(b) shows the PEB versus the sweep bandwidth. For a small sweep bandwidth, the loss in received energy dominates, and the PEB increases slightly to a local maximum at about 3~MHz. As the sweep bandwidth grows, the range gain dominates, and the PEB decreases to a local minimum at about 48~MHz. Beyond the minimum, the energy loss dominates again. This shape agrees with Section~\ref{sec:opt}, and a longer CPI lowers the PEB at every sweep bandwidth without changing the shape. Since $B_{\max}=30.6$~MHz of \eqref{eq:Bc1} lies below the local minimum, the candidates reduce to $0$ and $B_{\max}$, and $B_{\max}$ gives the smaller PEB. The grid search over the exact EFIM gives the optimal sweep bandwidths of 30.6, 30.8 and 31.3~MHz for CPIs of 100, 200 and 320~ms, and the PEB at $B_{\max}$ exceeds the optimal PEB by at most 0.98\%. In Fig.~\ref{fig:res1}(c), at the signal bandwidth of 100~MHz, Rainbow-FMCW lowers the PEB of the static rainbow by 42\%, from 1.72 to 1.00~m. Rainbow-FMCW with 108~MHz reaches the PEB of the static rainbow at 200~MHz, i.e., with 46\% less bandwidth. The PEB gain grows from 27\% at 200~MHz to 48\% at 50~MHz.

\begin{figure}[!t]
\centering
\includegraphics[width=0.6\textwidth]{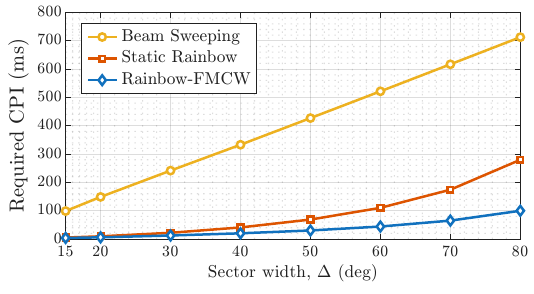}\\[1pt]
{\small (a)}\\[6pt]
\includegraphics[width=0.6\textwidth]{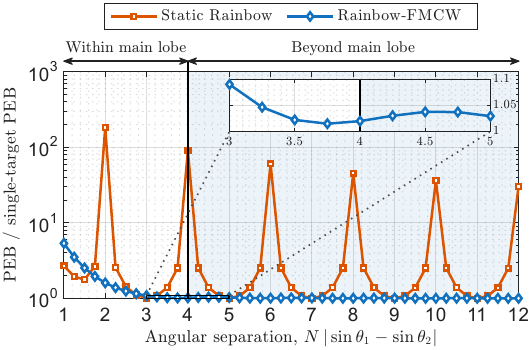}\\[1pt]
{\small (b)}
\caption{(a) CPI required to attain a PEB of 3~m, averaged over the directions in the sector, versus the sector width $\Delta$. (b) PEB with two targets, normalized by the single-target PEB, versus the angular separation. The shaded region marks the separations at or beyond the null-to-null beamwidth, i.e., $|\sin\theta_1-\sin\theta_2|\ge4/N$.}\label{fig:res2}
\end{figure}

\subsection{Initial Acquisition over a Wide Sector}

At the initial acquisition, the target direction is unknown, and the receiver surveils a sector of width $\Delta$. Rainbow-FMCW sets $B_{\rm sweep}=B_{\max}$ according to Remark~\ref{rem:acq}. Fig.~\ref{fig:res2}(a) compares the beam-sweeping baseline and the rainbow schemes in terms of the observation time, i.e., the CPI, required to attain a PEB of 3~m on average over the sector. The beam sweep scans the sector from one edge to the other with narrow beams steered by the TTDs and spaced by $2/N$ in $\sin\theta$, one direction per slot, and repeats the scan. Each direction is thus illuminated only once per scan, and the required observation time grows with the sector width. The rainbow schemes instead cover the whole sector simultaneously with $\alpha=\Delta/2$ and observe the target in every slot. For all three schemes, the PEB is computed from the FIM in \eqref{eq:fim} with the array gain toward the target in each slot. Rainbow-FMCW reduces the required observation time by 86--96\% compared with the beam sweep. The reduction relative to the static rainbow grows with the sector width, from 28\% at $15^\circ$ to 64\% at $80^\circ$. For $\Delta=80^\circ$, the beam sweep needs 713~ms and the static rainbow 280~ms, whereas Rainbow-FMCW needs only 100~ms. These results show that Rainbow-FMCW suits wide-area surveillance, including initial acquisition and reacquisition after abrupt target maneuvers, where the target direction is uncertain.

\subsection{Multi-Target Separability}

Fig.~\ref{fig:res2}(b) shows the PEB in the two-target evaluation. The two targets have the same echo amplitude, delay and Doppler shift, which is the hardest case to separate. Beyond the null-to-null beamwidth, i.e., for $|\sin\theta_1-\sin\theta_2|\ge4/N$, the PEB of Rainbow-FMCW remains close to its single-target value, e.g., within 2\% at $4/N$ and within 0.4\% at $12/N$. As Proposition~\ref{prop:3} states, Rainbow-FMCW preserves at least 98.35\% of the across-slot range information at these separations, and this information accounts for 92\% of the range information for the parameters in Table~\ref{tab:sim}. The static rainbow, in contrast, loses the within-slot range information whenever a sidelobe null of the nearest target falls on the passband of the observed target. Its PEB thus increases sharply near separations for which $|\sin\theta_1-\sin\theta_2|$ is a multiple of $2/N$, e.g., by a factor of 91, from 1.7~m to 157~m, at $4/N$, and is still 30 times the single-target PEB at $12/N$.

\begin{figure}[!t]
\centering
\includegraphics[width=0.693\textwidth]{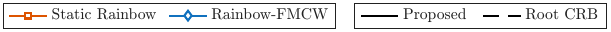}\\[2pt]
\includegraphics[width=0.32\textwidth]{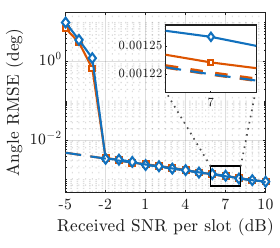}\hfill
\includegraphics[width=0.32\textwidth]{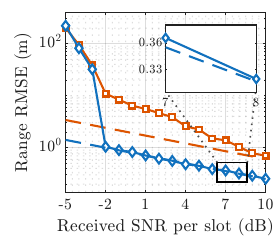}\hfill
\includegraphics[width=0.32\textwidth]{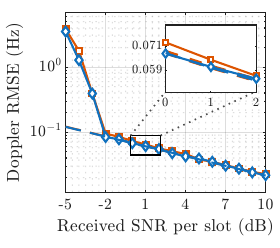}\\[1pt]
\makebox[0.32\textwidth]{\hspace*{0.0593\textwidth}\small (a) Angle}\hfill\makebox[0.32\textwidth]{\hspace*{0.0593\textwidth}\small (b) Range}\hfill\makebox[0.32\textwidth]{\hspace*{0.0593\textwidth}\small (c) Doppler shift}\par
\caption{RMSE of the proposed estimator (solid) and the root CRB (dashed) versus the received SNR per slot $\beta^2W_\ell/\sigma^2$, for the target in Table~\ref{tab:sim} with $L=321$ and, for Rainbow-FMCW, $B_{\rm sweep}=31.3$~MHz. Both schemes use the same estimator and grids in Table~\ref{tab:sim}. Each point averages \num{1000} trials with independent noise, and the residual delay of every trial is drawn uniformly over the residual-delay window $|\tau_c|\le\tau_{\rm w}$.}\label{fig:estline}
\end{figure}

\subsection{Virtual FMCW Estimator Performance}

Fig.~\ref{fig:estline} shows the RMSE of the angle, the range and the Doppler shift estimated by the proposed estimator versus the received signal-to-noise ratio (SNR) per slot, and the dashed lines mark the root CRBs. The static rainbow uses the same estimator with $B_{\rm sweep}=0$. For the angle and the Doppler shift, the root CRBs of the two schemes agree within 0.7\% at the same SNR per slot, as Proposition~\ref{prop:2} predicts. For the range, the RMSE of Rainbow-FMCW stays within 5\% of the root CRB from $-2$~dB, whereas that of the static rainbow remains 16\% above the root CRB even at 10~dB. The range RMSE of Rainbow-FMCW is thus lower than that of the static rainbow by up to 90\% at $-2$~dB. This gap arises because the range--Doppler map of the static rainbow is nearly flat along the delay axis, as in Fig.~\ref{fig:rdmap}(a), which makes its delay estimate susceptible to large outliers.

\begin{figure}[!t]
\centering
\includegraphics[width=0.6\textwidth]{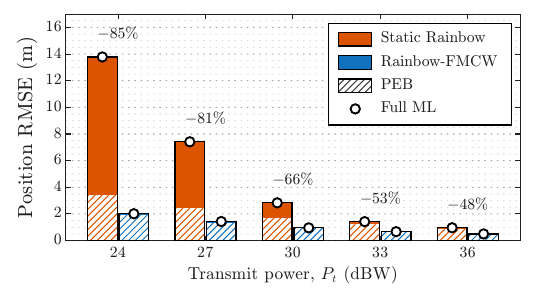}
\caption{Position RMSE of the proposed estimator versus the transmit power. The percentages give the RMSE reduction of Rainbow-FMCW relative to the static rainbow, both with the proposed estimator. Each value averages the same \num{1000} trials.}\label{fig:est}
\end{figure}

\subsection{RMSE Reduction and Power Saving}
Fig.~\ref{fig:est} shows the position RMSE versus the transmit power, with the PEB and the full ML benchmarks. After the first execution of Step II, the proposed estimator converges in 2.1 additional rounds on average. For both Rainbow-FMCW and static rainbow beamforming, the proposed estimator's position RMSE is  within 0.1\% of the corresponding full ML result at every transmit power, while requiring over four orders of magnitude fewer operations, as Fig.~\ref{fig:complexity} shows. Rainbow-FMCW at 27~dBW attains an RMSE of 1.43~m, equal to that of the static rainbow at 33~dBW, so Rainbow-FMCW attains the same accuracy with 6~dB less transmit power. At the same transmit power, the position RMSE of Rainbow-FMCW is 48--85\% lower from 24 to 36~dBW. At 24 and 27~dBW, even the full ML of the static rainbow exceeds the PEB by 300\% and 210\%, whereas the RMSE of Rainbow-FMCW stays within 5\% of the PEB from 24~dBW.

\section{Conclusion}
This paper has proposed Rainbow-FMCW, which forms virtual chirps through receive beam scheduling in bistatic LEO ISAC without modifying the communication system or adding hardware. The closed-form Fisher information analysis has revealed the structure of the range information and  identified design rules that add range information while preserving angle and velocity information at fixed received energy. The proposed estimator separates the delay from the Doppler shift and closely approaches the PEB with over four orders of magnitude fewer operations than the full ML search. 
Unlike static rainbow beamforming, Rainbow-FMCW exploits the receive beam schedule as a degree of freedom for ranging. By combining time-varying rainbow beamforming with FMCW processing of the echoes, the receiver can estimate target range using a chirp the satellite never sent. 

\appendices
\section{Proof of Proposition~\ref{prop:3}}\label{app:a}
{Consider two targets with arrival angles $\theta_1$ and $\theta_2$, where target 1 is the target of interest. Their echoes are in-phase and have identical delays, Doppler shifts and Doppler rates, so the two targets cannot be distinguished by these parameters alone. Applying \eqref{eq:mu} to the two targets gives $\mu_{\ell,m}=\mu^{(1)}_{\ell,m}+\mu^{(2)}_{\ell,m}$, where $\mu^{(q)}_{\ell,m}$ is the echo contribution from target $q$. Under the large-$N$ approximation in  \eqref{eq:G}, $\sin(\Delta\chi_\ell/2)\approx\Delta\chi_\ell/2$, the two echo profiles $\mu^{(q)}_{\ell,m}$ are proportional to $\mathrm{sinc}(u_{\ell,m})$ and $\mathrm{sinc}(u_{\ell,m}-\xi)$, respectively, where $\mathrm{sinc}(x)=\sin x/x$, $u_{\ell,m}=N\Delta\chi_\ell/2$ at $(f_m,\theta_1)$, and $\xi=\pi N|\sin\theta_1-\sin\theta_2|/2$ measures the angular separation of the two targets. As in \eqref{eq:Jtau}, let $\tilde f^{(q)}_\ell$ denote the weighted mean frequency of target $q$ in slot $\ell$. 
We fit a quadratic to these frequencies by minimizing
\begin{equation}
\sum^L_{\ell=1}W^{(q)}_\ell \Big( \tilde f^{(q)}_\ell-\sum^2_{i=0}c^{(q)}_i t^i_\ell\Big)^2,
\end{equation}
where $W^{(q)}_\ell$ is the energy received from target $q$ in slot $\ell$, as in \eqref{eq:Jtau},  $c^{(q)}_i$ are the fitted coefficients, and $b_\ell=\tilde f^{(q)}_\ell-\sum_{i=0}^2 c^{(q)}_i t^i_\ell$ is the residual. 
 Let $\mathbf d_{\tau_q}\in\mathbb C^{LM}$ stack  $\partial\mu_{\ell,m}/\partial\tau_q$ over $(\ell,m)$. Only $\mu_{\ell,m}^{(q)}$ depends on $\tau_q$. Using this fit, we decompose each entry into within-slot, across-slot, and
quadratic-fit components as follows:
\begin{equation}
 \begin{aligned}
 [\mathbf d_{\tau_q}]_{\ell,m}&=\frac{\partial \mu_{\ell,m}}{\partial \tau_q}
= \frac{\partial \mu_{\ell,m}^{(q)}}{\partial \tau_q}=-j2\pi f_m\mu^{(q)}_{\ell,m}\\
 &=\underbrace{-j2\pi(f_m-\tilde f^{(q)}_\ell)\mu^{(q)}_{\ell,m}}_{[\mathbf d^{\rm wi}_{\tau_q}]_{\ell,m}}\,\underbrace{-\,j2\pi b_\ell\mu^{(q)}_{\ell,m}}_{[\mathbf d^{\rm ac}_{\tau_q}]_{\ell,m}}-j2\pi\big(c^{(q)}_0+c^{(q)}_1t_\ell+c^{(q)}_2t_\ell^2\big)\mu^{(q)}_{\ell,m}.
 \end{aligned}\label{eq:delay_decomp}
\end{equation}
Here, $b_\ell$ is common to the two targets, as their virtual chirps follow the same frequency sweep. Let $\mathcal S_q$ be the vector space spanned by the derivatives with respect to the parameters of the $q$-th target other than $\tau_1$. The total and across-slot range information for target 1 in the presence of target 2, \(J_\tau^{\rm multi}\) and \(J_\tau^{\rm ac,multi}\), are \(2/\sigma^2\) times the squared norms of the orthogonal projections of \(\mathbf d_{\tau_1}\) and \(\mathbf d_{\tau_1}^{\rm ac}\), respectively, onto the orthogonal complement of \(\mathcal S_1+\mathcal S_2\).}

{Let $\gamma=\frac{\langle\mathbf d^{\rm ac}_{\tau_1},\mathbf d^{\rm ac}_{\tau_2}\rangle}{\|\mathbf d^{\rm ac}_{\tau_1}\|\|\mathbf d^{\rm ac}_{\tau_2}\|}$ be the correlation of the across-slot components of the two targets, where $\langle\mathbf x,\mathbf y\rangle=\Re\{\mathbf x^{\mathsf H}\mathbf y\}$. As $c^{(q)}_0$, $c^{(q)}_1$, and $c^{(q)}_2$ minimize the across-slot term, $\mathbf d^{\rm ac}_{\tau_1}$ and $\mathbf d^{\rm ac}_{\tau_2}$ are orthogonal to every derivative in $\mathcal S_1+\mathcal S_2$ except $\mathbf d_{\tau_2}$. The Gram--Schmidt residual of $\mathbf d^{\rm ac}_{\tau_1}$ against $\mathbf d^{\rm ac}_{\tau_2}$, $\mathbf e=\mathbf d^{\rm ac}_{\tau_1}-\gamma\tfrac{\|\mathbf d^{\rm ac}_{\tau_1}\|}{\|\mathbf d^{\rm ac}_{\tau_2}\|}\mathbf d^{\rm ac}_{\tau_2}$, is thus orthogonal to $\mathcal S_1+\mathcal S_2$, and
\begin{equation}
 J_\tau^{\rm ac,multi}=\frac{2}{\sigma^2}\min_{\mathbf q\in\mathcal S_1+\mathcal S_2}\|\mathbf d^{\rm ac}_{\tau_1}-\mathbf q\|^2\ge\frac{2}{\sigma^2}\frac{\langle\mathbf d^{\rm ac}_{\tau_1},\mathbf e\rangle^2}{\|\mathbf e\|^2}=(1-\gamma^2)J_\tau^{\rm ac},
\end{equation}
where $J_\tau^{\rm ac}=\frac{2}{\sigma^2}\|\mathbf d^{\rm ac}_{\tau_1}\|^2$. Inserting $\mu^{(1)}_{\ell,m}$ and $\mu^{(2)}_{\ell,m}$ into $\gamma$ gives $\gamma=\mathrm{sinc}\,\xi$, so that $1-\gamma^2>0.9835$ for $|\sin\theta_1-\sin\theta_2|\ge4/N$.}

{In static rainbow beamforming, the weighted mean frequency is constant across slots, so $b_\ell=0$. Let $\rho=\frac{\langle\mathbf d^{\rm wi}_{\tau_1},\mathbf d^{\rm wi}_{\tau_2}\rangle}{\|\mathbf d^{\rm wi}_{\tau_1}\|\|\mathbf d^{\rm wi}_{\tau_2}\|}$ denote the correlation of the within-slot components. As $\mathbf d_{\tau_1}-\mathbf d^{\rm wi}_{\tau_1}$ lies in $\mathcal S_1$ and $\mathbf d^{\rm wi}_{\tau_2}$ in $\mathcal S_2$,
\begin{equation}
 J_\tau^{\rm multi}=\frac{2}{\sigma^2}\min_{\mathbf q\in\mathcal S_1+\mathcal S_2}\|\mathbf d_{\tau_1}-\mathbf q\|^2\le\frac{2}{\sigma^2}\min_{a\in\mathbb R}\|\mathbf d^{\rm wi}_{\tau_1}-a\mathbf d^{\rm wi}_{\tau_2}\|^2=(1-\rho^2)J_\tau,
\end{equation}
where $J_\tau=\frac{2}{\sigma^2}\|\mathbf d^{\rm wi}_{\tau_1}\|^2$. Since $[\mathbf d^{\rm wi}_{\tau_1}]_{\ell,m}\propto\sin u_{\ell,m}$ and $[\mathbf d^{\rm wi}_{\tau_2}]_{\ell,m}\propto\sin(u_{\ell,m}-\xi)$, $\mathbf d^{\rm wi}_{\tau_1}$ and $\mathbf d^{\rm wi}_{\tau_2}$ are parallel, i.e., $\rho=\pm1$, for $\xi$ a multiple of $\pi$. As $\xi=\pi N|\sin\theta_1-\sin\theta_2|/2$, $J_\tau^{\rm multi}=0$ and the PEB in \eqref{eq:pebcf} becomes unbounded whenever $|\sin\theta_1-\sin\theta_2|$ is a multiple of $2/N$.}
\section{Closed-Form Expression for PEB}\label{app:b}
The across-slot term in \eqref{eq:Jtau} can be rewritten as
\begin{equation}
 W\min_{\mathbf c}\bigg(\mathbf c^{\mathsf T}\mathbf G\mathbf c-2\mathbf v^{\mathsf T}\mathbf c+\frac1L\sum_\ell\tilde f_\ell^2\bigg),
 \label{eq:lsGv}
\end{equation}
where $\mathbf c=[c_0,c_1,c_2]^{\mathsf T}$, and
\begin{equation}
 \mathbf G=\frac1L\sum_\ell\begin{bmatrix}1\\t_\ell\\t_\ell^2\end{bmatrix}\begin{bmatrix}1&t_\ell&t_\ell^2\end{bmatrix},\quad
 \mathbf v=\frac1L\sum_\ell\tilde f_\ell\begin{bmatrix}1\\t_\ell\\t_\ell^2\end{bmatrix}.
 \label{eq:Gv}
\end{equation}
The minimizer of \eqref{eq:lsGv} is $\mathbf c=\mathbf G^{-1}\mathbf v$. For the triangular sweep in \eqref{eq:tri} and large $L$, the minimum in \eqref{eq:lsGv} becomes $B_{\rm sweep}^2/192$.

Substituting the minimum yields
\begin{equation}
J_\tau=\kappa4\pi^2W\Big[\var_\ell(f)+\frac{B_{\rm sweep}^2}{192}\Big].
 \label{eq:Jtaufin}
\end{equation}
Let $A_\theta(\mathbf{p})$ and $A_\tau(\mathbf{p})$ denote the angle term and the delay term of \eqref{eq:pebcf} at $x=0$, respectively, where $x=B_{\rm sweep}/B_{\rm sig}$. Since $B_{\rm map}=B_{\rm sig}(1-x)$, the passband toward the target narrows by the factor $1-x$. The received energy $W$, and $J_\theta$, decrease by the same factor, which is the energy loss. The variance $\var_\ell(f)$ of the observed frequency decreases by $(1-x)^2$. With $J_\theta$ of \eqref{eq:Jtheta} and $J_\tau$ of \eqref{eq:Jtaufin}, \eqref{eq:pebcf} becomes
\begin{equation}
 \mathrm{PEB}^2(x)=\underbrace{\frac{1}{1-x}}_{\text{energy loss}}\Big[A_\theta(\mathbf{p})+\frac{A_\tau(\mathbf{p})}{g(x)}\Big],
 \label{eq:pebx}
\end{equation}
where
\begin{equation}
 g(x)=\underbrace{(1-x)^2}_{\text{within-slot}}+\underbrace{\frac{B_{\rm sig}^2x^2}{192\var_\ell(f)}}_{\text{across-slot}},
 \label{eq:gx}
\end{equation}
and $\var_\ell(f)$ is taken at $x=0$. The derivative of \eqref{eq:pebx} is
\begin{equation}
 \frac{\partial\,\mathrm{PEB}^2(x)}{\partial x}=\frac{A_\theta(\mathbf{p}) g^2(x)+A_\tau(\mathbf{p})\big[g(x)-(1-x)g'(x)\big]}{(1-x)^2g^2(x)}.
 \label{eq:dpeb}
\end{equation}
The denominator of \eqref{eq:dpeb} is positive, so the numerator sets the sign of the derivative. The second derivative of the numerator is $2A_\theta(\mathbf{p})\big[g'^2(x)+g(x)g''(x)\big]+3A_\tau(\mathbf{p}) g''(x)$, which is positive since $g(x)>0$ and $g''(x)>0$. The numerator is therefore convex in $x$. The numerator equals $A_\theta(\mathbf{p})+3A_\tau(\mathbf{p})$ at $x=0$ and $g(1)\big[g(1)A_\theta(\mathbf{p})+A_\tau(\mathbf{p})\big]$ at $x=1$, and both values are positive. A convex function that is positive at both ends is negative on at most one interval. The squared PEB thus has at most one local maximum followed by at most one local minimum. Since the square root is strictly increasing, the PEB and its square attain their local extrema at the same points.

\section{Derivation of the Acquisition Rule}\label{app:c}
Let $x_{\max}=B_{\max}/B_{\rm sig}=1-(1+\varepsilon)^{-2}$. From \eqref{eq:pebx}, $\mathrm{PEB}^2(x_{\max})<\mathrm{PEB}^2(0)=A_\theta(\mathbf{p})+A_\tau(\mathbf{p})$ holds if and only if
\begin{equation}
\frac{A_\theta(\mathbf{p})}{A_\tau(\mathbf{p})}<\omega(\varepsilon)\triangleq\frac{1-x_{\max}-1/g(x_{\max})}{x_{\max}}.
 \label{eq:gammaeps}
\end{equation}
For half-wavelength spacing and large $N$, $\var_\ell(h_\theta)\approx\pi^2N^2\cos^2\theta/12$, and the position derivatives in \eqref{eq:pebcf} have the norms $\|\partial\mathbf p/\partial\theta_c\|=R_{\rm Rx}/\cos(\vartheta_{\rm b}/2)$ and $\|\partial\mathbf p/\partial\tau_c\|=c/(2\cos^2(\vartheta_{\rm b}/2))$. From \eqref{eq:Jtheta}, \eqref{eq:Jtaufin} and \eqref{eq:pebcf} at $x=0$, the maximum of the left side of \eqref{eq:gammaeps} is bounded as
\begin{equation}
 \frac{A_\theta(\mathbf{p})}{A_\tau(\mathbf{p})}\approx192\Big(\frac{R_{\rm Rx}}{cN}\Big)^2\frac{\var_\ell(f)\cos^2(\vartheta_{\rm b}/2)}{\cos^2\theta}\le192\Big(\frac{R_{\max}}{cN}\Big)^2\frac{\var_\ell(f)}{\min_{|\theta-\theta_0|\le\alpha}\cos^2\theta},
 \label{eq:ratioprop}
\end{equation}
where $R_{\max}$ is the largest $R_{\rm Rx}$ in the surveillance region and $\alpha$ is the angular half-width of the sector that covers that region.
\frenchspacing
\bibliographystyle{IEEEtran}
\bibliography{refs}
\end{document}